\documentclass[11pt]{article}

\usepackage[T1]{fontenc}
\usepackage[utf8]{inputenc}
\usepackage{lmodern}
\IfFileExists{mathdesign.sty}{%
  \usepackage[bitstream-charter]{mathdesign}}{%
  \usepackage{charter}\usepackage{amssymb}\usepackage[italic]{mathastext}}
\usepackage[scaled=0.92]{helvet}

\usepackage[a4paper,margin=0.95in]{geometry}
\usepackage[expansion=false]{microtype}
\usepackage{amsmath}
\usepackage{bm}
\usepackage{booktabs}
\usepackage{multirow}
\usepackage{graphicx}
\usepackage{float}
\usepackage{placeins}
\usepackage{needspace}
\usepackage[table]{xcolor}
\usepackage{tikz}
\usepackage{pgfplots}\pgfplotsset{compat=1.17}\usepgfplotslibrary{fillbetween}
\usetikzlibrary{positioning,arrows.meta}
\usepackage{tabularx}
\newcolumntype{Y}{>{\centering\arraybackslash}X}
\newcolumntype{I}{!{\color{gray!55}\vrule width 0.5pt}}
\newcolumntype{J}{!{\color{gray!60}\vrule width 1pt}}
\usepackage[eulergreek]{sansmath}
\definecolor{tabhead}{RGB}{33,66,107}
\definecolor{tabzebra}{RGB}{234,240,247}
\definecolor{tstyle}{HTML}{F0287F}\definecolor{tair}{HTML}{00A6F0}\definecolor{tepv}{HTML}{12B05A}
\definecolor{hact}{RGB}{58,110,165}\definecolor{hpass}{RGB}{110,70,200}\definecolor{hcarry}{RGB}{38,128,138}
\newcommand{\hc}[1]{\textcolor{white}{\sffamily\bfseries #1}}
\newcommand{\tabstyle}{\sffamily\sansmath\arrayrulecolor{tabhead}\renewcommand{\arraystretch}{1.25}}
\usepackage{enumitem}
\usepackage[font=small,labelfont=bf]{caption}
\usepackage{authblk}
\usepackage[numbers,sort&compress]{natbib}
\usepackage[colorlinks=true,linkcolor=blue!55!black,citecolor=blue!55!black,urlcolor=blue!55!black]{hyperref}
\usepackage[capitalise,noabbrev]{cleveref}

\newcommand{\notesize}{\fontsize{7.2}{8.6}\selectfont}
\setlist{nosep,leftmargin=*}
\setlist[1]{leftmargin=2.0em}
\setlist[itemize,1]{leftmargin=1.8em}
\usepackage{titlesec}
\titleformat*{\section}{\large\sffamily\bfseries}
\titleformat*{\subsection}{\normalsize\sffamily\bfseries}
\titleformat*{\paragraph}{\normalsize\bfseries}
\titlespacing*{\paragraph}{0pt}{1.1ex plus .3ex minus .1ex}{0.5em}

\newcommand{\act}[1]{\textsc{#1}}
\newcommand{\vVis}{\emph{Visible only}}
\newcommand{\vLast}{\emph{Last seen}}
\newcommand{\vPff}{\emph{Leaked PFF estimates}}
\newcommand{\vLate}{\emph{Last seen with player descriptors}}

\title{\sffamily\bfseries\fontsize{13.4}{17}\selectfont Who Is on the Pitch Matters:\\Skill-Aware Intention Forecasting from Broadcast Tracking in Soccer}

\author[1]{Andrei Shelopugin\thanks{Corresponding author: \href{mailto:shelopuginandrey@gmail.com}{shelopuginandrey@gmail.com}}}
\author[2]{Kirill Klem}
\author[1]{Nikita Vasyukhin}
\affil[1]{Independent Researcher}
\affil[2]{Central University}
\date{December 2026}

\renewenvironment{abstract}{\par\begin{center}\small\bfseries Abstract\end{center}\vspace{-0.6em}\noindent\ignorespaces}{\par\medskip}
\begin{document}

\maketitle

\begin{abstract}
\noindent
Most models that forecast what a soccer player will do with the ball treat the
players as interchangeable: two players in the same spot get the same forecast,
whoever they are. Most of the few that take identity into account do it
through a player ID. An ID adds one dimension per player, so it needs a lot of data for
every one of them and overfits when a season or two is all there is; it also
says nothing about a player the model has not seen.
We model the players as individual agents instead, each described by what he usually does and how
well: a few statistics and ratings from his club seasons before the tournament. We test this on
broadcast tracking of the 2022 FIFA World Cup. At every action on the ball we
forecast the type of action, and for a pass the intended receiver, the height
and the end point; for a carry, its end point. First, the network reads the
scene: where every player is and how he moves, but not who he is. Then the descriptors
are added, and each forecast gets its own set of them. In cross-validation over 44 matches
and on ten held-out test matches, the descriptors improve the forecast of the action and of the
receiver, and both improve even for players the model never saw in training. Broadcast tracking needs
one more step: the provider's estimates of players outside the camera view use
later frames. We replace them with an honest state, each unseen player standing
where he was last seen, which recovers about two fifths of the leaked gain.
Finally, a professional analyst judged every action in the 90 minutes of the World Cup final;
where he would have chosen another action, the model is less sure of the
player's choice too.
The code is at \url{https://github.com/andreyshelopugin/WhoIsOnThePitch}.
\end{abstract}


\bigskip

\section{Introduction}\label{intro_sec}

Soccer is a complex game: twenty-two players interact in long continuous
phases of play. On top of that, every player is different. Each brings his own skills and
habits to the pitch: some dribble well, some pass well, others stand out in
other parts of the game. The same situation can therefore play out in very different ways
depending on who is involved, and this is a large part of what makes the game so
hard to model. This is also why coaches and scouts study individual players so
closely.

At every moment, the player on the ball has to choose what to do next, and the
range of options is huge. He can pass, dribble, carry the ball into space,
shoot or simply clear it away. Each of these choices has many versions.
A pass can go to any teammate or into space, along the ground or through the
air, slow or fast, curled or straight, to the feet or ahead of the runner.
Forecasting this choice is useful in many places. It
is needed to evaluate decisions, to find the options a player did not see, and
to simulate how a match would go with a different line-up.

When an action fails, there are two very different explanations. The player may
have made a poor decision, or he may have made a good decision and executed it
badly. A pass that is intercepted can be a bad idea, or a good idea played
slightly off target. It also works the other way round: a winger sends in a
cross, the ball flies over the goalkeeper and drops into the net. By the outcome
it is a wonderful shot; by the intention it was a cross, and a poorly struck one,
whatever the winger says after the match. Evaluating players fairly requires telling the decision and the
execution apart, and most data do not. We model the decision itself, not
its outcome, so that execution can then be judged against it.

A good forecast has to know who is on the ball. Take a player facing a
defender. A winger who beats his man most of the time may well try to dribble
past him. A centre-back who rarely dribbles will usually pass. The same holds
for the receivers. A high ball to the far post makes sense when the striker
there is strong in the air, and much less sense when he is not. So the right
choice depends on the players involved, and not only on where everybody
stands.

Most models of soccer decisions ignore this. They see the locations and speeds
of the players, but not who the players are. Two players in the same spot get
the same forecast. In effect, the models treat players as interchangeable.

Other sports moved away from this assumption long ago. In basketball, models of
possession value have been player-specific for about ten years
\citep{cervone2016multiresolution}. Each ball-carrier has
his own tendencies to pass, drive and shoot. In tennis, a model learns the
style of each player from his shots \citep{wei2016thin}. In cricket,
\citet{gurpinar2020stokes} go a step further: they describe the batsman and the
bowler by measured rates from their recent deliveries, pulled towards the
average for players with little history, and the forecast of the shot
improves.

Soccer has not caught up. A few models add a learned identity for each
player \citep{romero2026nextevent, lee2025eventgpt}. Such an identity is only
an index. It says nothing about what the player is good at, and it can only be
learned from his games in the training data. This matters in practice:
tracking data are costly and cover far fewer matches than event data, which are
cheaper and span many more leagues and seasons. We take the other route. We measure the skills of each
player on large event data and use these measures in a model trained on a much
smaller tracking dataset. A player who appears in only a few tracked games, or
in none, is still described.

Knowing who the players are matters beyond forecasting, too. Some work searches for the best strategy for a team and
leaves the question of individual players for the future
\citep{rahimian2022beyond}. The strategy found in this way advises several
teams to play more short passes, whoever their players are. Such advice is hard to use. A team without good
passers gains little from being told to pass more. We think the dependence goes
the other way. Which option is best depends on who has to carry it out. A model of
what each player is able to do should therefore come before the search for the
best strategy, not after it.

There is also a practical problem: the data. Tracking from broadcast video only
sees the players inside the camera frame. Filling in the others is a
well-studied problem \citep{omidshafiei2022multiagent, everett2023inferring,
xu2023uncovering, choi2025midas}. It is mostly treated as filling a gap between
two sightings: where the player disappeared and where he appeared again. With
both ends known, the task is well constrained, and even a cubic spline through
the two points is a strong baseline. A forecast does not have this luxury:
at the moment of the decision the second sighting lies in the future, and
without it the location of an unseen player quickly becomes uncertain. The
estimated locations that providers ship for unseen players may be made in the
same two-sided way (\cref{leak_sec}).

In this paper we forecast what the player on the ball decides to do, at every such
decision of the 2022 FIFA World Cup (\cref{problem_sec} says exactly which actions count). We predict the type of action, the
intended receiver of a pass, the height and end point of a pass, and the end
point of a carry. The labels describe what the player intended, not what
happened. We make three contributions.
\begin{enumerate}
  \item \textbf{Skills from event data, decisions from tracking.} We measure
  the skill and style of each player on event data from his club seasons
  before the tournament, which exist for players of the main professional
  leagues. We
  then use these measures in a model trained on a much smaller set of tracked
  matches. The network has two
  stages, trained together. The first reads the scene: where the players are
  and how they move, without knowing who they are. The second is a set of
  prediction heads, one for each decision (the action, the receiver and so on).
  Each head combines the scene with the descriptors of the players involved,
  and reads only those that matter for its decision. Keeping identity out of the
  first stage stops the network from memorising
  individual players from a few dozen matches (\cref{fusion_sec}).
  \item \textbf{An expert look at the decisions.} Data record what happened,
  not whether it was a good idea. A professional analyst went through 1\,740
  actions on the ball in regular time of the World Cup final and marked, for each, whether a better option
  was available. He agreed with the player in 95.2\% of the actions. In 3.4\%
  the type of action was right but he preferred another option, usually another
  receiver, and only in 1.4\% did he prefer a different type of action. Most
  of his doubts concern one decision, the dribble: he endorsed 93.4\% of passes
  but only 76.6\% of dribbles. Where the analyst would have chosen another action, the
  model is also less sure of the player's choice (\cref{res_expert_sec}).
  \item \textbf{Honest null results.} Several plausible features did not help:
  FIFA video-game ratings, recent physical load, the defensive record of the
  nearest opponent, the position label, and a gate that switches the descriptors
  by situation. The most interesting of them is a network
  that fills in the unseen players itself, as part of the decision model, and
  learns this filling from the decisions. The idea is attractive, but on our
  data it did not beat the simple last-seen location. We report all of them
  (\cref{res_negative_sec}).
\end{enumerate}

\section{Related Work}\label{related_work_sec}

\paragraph{Valuing players against an average player.}
Much of sports analytics rates players this way. A model learns from all
players at once how much an action, such as a pass or a carry, changes a
team's chances to score \citep{power2017not, fernandez2021framework}. A
player's rating is then how much his actions add beyond what an average player
would be expected to achieve. Models based on reinforcement learning work in the
same way: they learn the value of actions \citep{liu2020deep, luo2020inverse} or
the reward a team is chasing \citep{rahimian2021inferring}, at the level of the
team. For rating players this design is right: the model has to treat all
players the same way; otherwise, a difference in ratings could come from the
model and not from the players.
A forecast of decisions answers a different question, what this particular
player will do, and there the same assumption gets in the way.

\paragraph{Player identity in models of decisions.}
When individual players do enter a model, they usually enter as an identity
learned from the same data. In ice hockey, \citet{liu2020agent} learn a
representation of each player by predicting who is acting in a given situation.
They also report that a plain one-hot player identity made an expected-goals
model worse: its AUC fell from 0.86 to 0.70. As future work they propose to
combine player representations with modelling player interactions, and to learn
representations of line-ups given full observations of the players on the ice. In soccer, \citet{romero2026nextevent} study the impact of
team and player information on predicting the type of the next event. This
information is an identifier of the team and of the player, each one-hot or
learned as an embedding, plus a four-class position label. Nothing describes what the
player is good at. The identifiers also belong to the player who made the last
observed event, not to the one who makes the next \citep[eq.~1]{romero2026nextevent}:
after a pass, the model knows the passer, while the next event is usually made
by the receiver. The model sees only the last one or three events and no other
players. They conclude that team and player
embeddings do not substantially improve the predictions. With only an identifier,
and that of the previous player, this is hardly surprising. \citet{lee2025eventgpt} condition a GPT-style event
model on the identities of the players on the pitch and use them to swap one
player for another, but they do not measure how much these identities contribute. In basketball, \citet{hoopeval2026} add a learned player embedding to
every node of a graph built from tracking data, and show the effect of the embedding on a single
possession rather than with an ablation. For match outcomes,
\citet{wang2025higformer} learn player embeddings from graphs of past matches
and swap star players into a team. In each of the three teams they try, at
least two of the four stars, forwards and a centre-back alike, change the forecast by
exactly the same amount \citep[Table~4]{wang2025higformer}. Generative models of play make the same choice.
JointDiff \citep{capellera2026jointdiff} generates the trajectories of all
players together with the possession of the ball, and its follow-up
\citep{capellera2027narrate} adds a narration of the events. It generates
ten-second scenes, among others from the same World Cup tracking, and can edit
the narration, for example change the receiver of a pass, to change the play;
the players in these scenes are slots ordered by tactical role, not
individuals. A model of who is on the pitch could serve such a simulator as
the policy of the player on the ball.

Separating a player's contribution from his teammates' is an old problem.
Plus-minus in hockey and basketball credits a player with
the goals or points scored while he is on the ice or the court, so a weak player
who shares a line with stars looks strong. Adjusted plus-minus was built to
separate a player from his teammates and opponents by regression
\citep{macdonald2011regression}, and even then it needs strong regularization,
because the same players keep appearing together \citep{sill2010improved}. A
learned identity repeats this in a neural network: it is fitted to the outcomes
a player took part in, so it takes in his teammates and his team. Instead, we describe each player by how he usually plays.

Earlier work by one of us adds per-player ratings in
aerial and ground duels to a possession-value model
\citep{shelopugin2026expected}, but uses them only to value actions, not to
forecast them. We are not aware of work that measures, on soccer
tracking data, how much information about the players improves the forecast of
their decisions. This is the question we take up.

\paragraph{Forecasting actions and receivers.}
Models of the next event in a match, such as the transformer of
\citet{simpson2022seq2event}, work on event data, where each event is a single
point and the other players are not visible. They also forecast what happens next rather
than what the player intends, and fit the location of the next event by
squared error \citep{simpson2022seq2event}: when a passer has two good
options, such a forecast lands between them. \citet{yeung2023transformer} avoid this by
forecasting one of 20 pitch zones with cross-entropy, which can give weight to
both options. But cross-entropy treats these areas as unrelated classes: a miss into the
neighbouring area costs as much as a miss across the pitch, and each area is
too coarse for the end point of a pass.

On tracking data, where pass destinations can be predicted from the full scene,
they have been learned as probability maps over the pitch
\citep{fernandez2021soccermap}. \citet{spearman2017physics} estimate who
will receive a pass from the time each player needs to reach the ball and to
control it. The velocity of the ball is taken from the first 0.4~s of its
flight, so the direction of the pass is already known; the authors attribute
part of the remaining error to player tendencies their model leaves out. The
intended receiver has been predicted from body orientation \citep{arbues2020orientation}, from video of the players' body movements together with their trajectories
\citep{honda2022pass}, and
with graph attention over all players \citep{kim2026defcon}. For corner kicks,
\citet{wang2024tacticai} predict which player touches the ball first and give
every node the player's height and weight; otherwise the players are
anonymous, and the effect of these two attributes is not measured. In American
football, \citet{burke2019deepqb} predicts which receiver the quarterback will
target. In an experimental variant he keeps the lower layers, trained on all
quarterbacks, and retrains the upper, decision layers on the passes of a single
quarterback; for Drew Brees the accuracy rises to 64\%. This split, shared
physics and individual decisions, is close in spirit to ours. His decision
layers, however, have to be refitted on each passer's own passes, which only
a starting quarterback has enough of, and the size and strength of the
receivers are, in his words, not fully accounted for. \citet{robberechts2023unxpass} rate a pass by how much more value it
promises than the most likely pass in the same situation, and call this
creativity. In effect, this measures how effective a decision is compared with
what a typical player would do. Whether the typical pass is also the right one
for this particular passer is left open, and a pass that only a few players can
execute may look atypical simply because most players avoid it; the authors themselves name
player-specific models as future work. \citet{ide2026strategic} value the
actions of all 22 players as a multi-agent game; each player is a slot in the
possession rather than a persistent identity, and the authors also name
player-specific ability as future work. Apart from Burke's single-quarterback variant, the
height and weight in TacticAI and the height of the tallest attacker, which \citet{ide2026strategic} use to value
long balls, none of these models knows who the passer or the possible receivers are, beyond where they stand and
how they move.

\paragraph{Expert judgement of decisions.}
Experts have rated soccer actions before, but for other purposes.
\citet{chawla2017classification} had two observers rate the quality of 2\,932
passes from four Premier League matches on a six-point scale and trained
classifiers to reproduce the rating from tracking data. Each pass was rated on
its own, not against the options the passer had.
\citet{dick2022can} had four coaches rate how available each player was
in 60 situations and compared the ratings with their model of availability.
\citet{overmeer2025revisiting} asked a panel of experts, including members of
the Dutch football association, which of two modified game states gives the
more valuable pass, and used 50 such pairs to test value models. We ask a
different question: for every action on the ball in a match, was a better
option available? And we use the answers to check a model trained only on what
the players did, not to train one.

\paragraph{Filling in missing players.}
Tracking data often misses some players, and several methods reconstruct their
paths. The Graph Imputer samples the paths of off-screen players from what
happened before and after the gap \citep{omidshafiei2022multiagent}. MIDAS
predicts locations, velocities and accelerations, accumulates the predicted
velocities forward and backward in time, and combines these estimates in a
learned ensemble \citep{choi2025midas}. TranSPORTmer treats the pattern of missing values as part
of the task \citep{capellera2024transportmer}, and \citet{everett2023inferring}
infer the locations of all players from event data alone, where about 95\% of
the locations are missing. These methods look at both sides of a gap. This is fine when the
aim is to describe a match that has already been played, for example to count
how far and how fast each player ran. It is not fine at the
moment of a decision, because the later frames already show what the player did. \citet{choi2026trainingfree} fills in off-screen players
from the current frame only, for real-time measures of space such as pitch
control; the aim there is to measure space, not to forecast decisions.
\Cref{leak_sec} shows that the off-camera estimates of a commercial tracking
product appear to make the same choice. Our replacement follows a simple idea from work on missing
data: a crude fill-in works well when it still tells the model what is missing
\citep{perezlebel2022benchmarking, bertsimas2024simple}. We keep the last
location where a player was seen, together with how long ago that was.

\section{Problem Formulation}\label{problem_sec}

We predict intentions at \emph{control actions}: moments at which a single
player is unambiguously in possession of the ball and the action taken is
selected rather than imposed. These are passes, shots, dribbles, carries and
set pieces, together with clearances played from control. Events without this control, such as
aerial duels, tackles, blocks, saves and deflections, are excluded. In them the player has no
control of the ball and little choice: the aim may be just to reach the ball
first, and where it goes depends more on the opponent and on chance. A
\emph{possession} is a sequence of control actions by one team: it ends only when
the other team makes a control action, so a loose ball, a duel or a deflection
does not end it.

Each decision point is labelled with one of four intentions: \act{pass},
\act{carry}, \act{shot} and \act{clearance}. The main split is simple: a
\act{pass} gives the ball to someone else, a \act{carry} keeps it. Controlling
the ball, carrying it and dribbling all keep it, so they form one \act{carry}
class. Even controlling the ball is a choice: the player could have
passed first time instead. Likewise he could carry on with his first
touch or control it first and then carry. A dribble is a carry that met a defender;
whether that happens depends on the defence. A failed
action keeps the label of what the player tried to do: a pass that is
intercepted is still a pass.\label{sec:alphabet_bias} Dropping failed actions, or labelling them by
what happened, would bias the data: simple passes usually arrive, while
risky ones often fail, so a model trained only on what succeeded would see
too few of the difficult options and learn that players rarely try them. It
would also put the outcome into the label.

\needspace{32\baselineskip}%
The forecast is a structured distribution (\cref{fig:targets}):
\begin{itemize}
  \item the intention $A$ over the four classes (pass, carry, shot,
  clearance);
  \item for a pass:
  \begin{itemize}
    \item[--] the intended receiver $R$ among the teammates;
    \item[--] given the receiver, the height $H\in\{0,1\}$, high or not;
    \item[--] given the receiver, the pass end point $E_p\in\mathbb{R}^2$;
  \end{itemize}
  \item for a carry, the end point $E_c\in\mathbb{R}^2$, the ball location at
  the next touch.
\end{itemize}
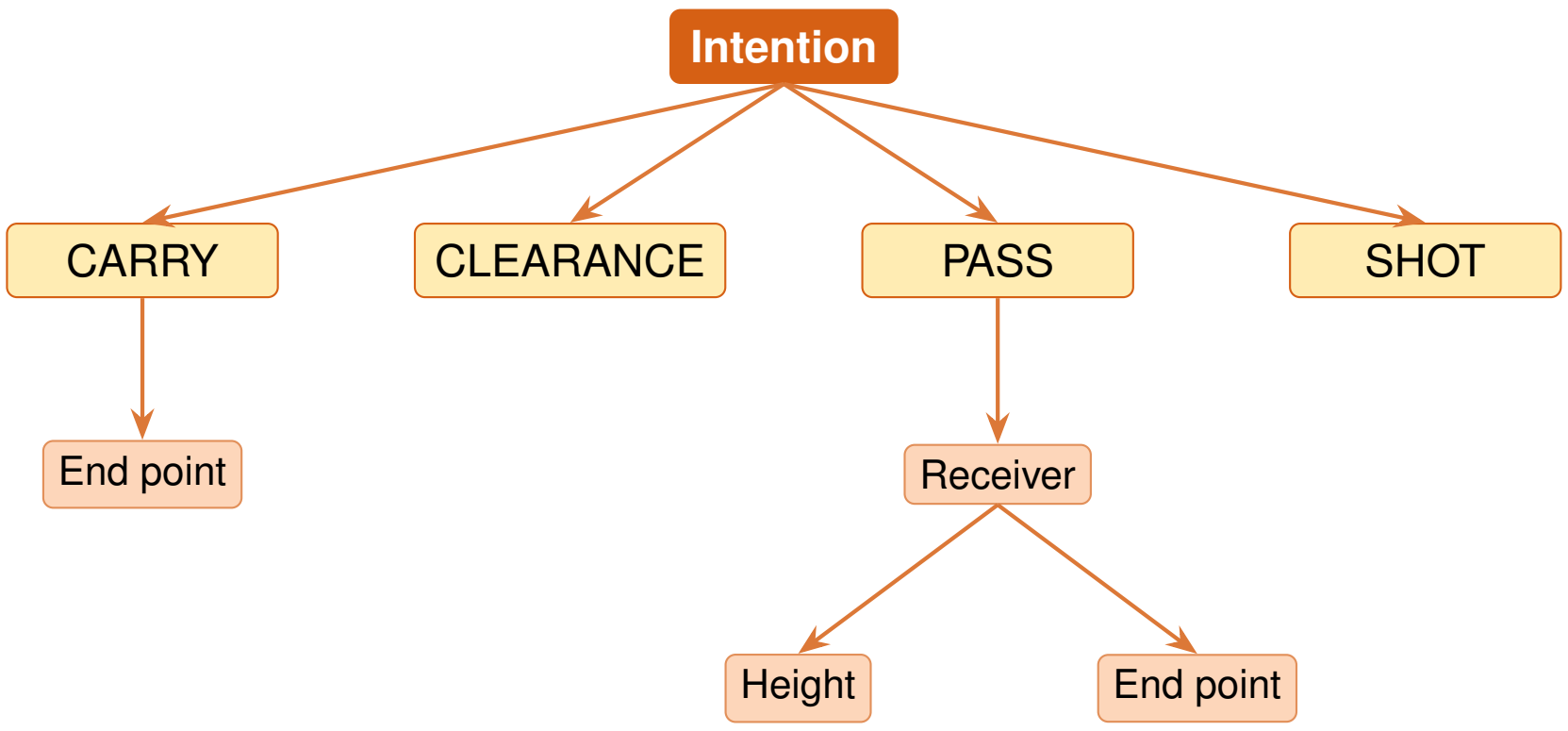
\begin{figure}[H]%
  \vspace{3mm}
  \centering
  \definecolor{figdeep}{RGB}{214,96,20}
  \definecolor{figfill}{RGB}{255,236,179}
  \definecolor{figtgt}{RGB}{253,214,186}
  \begin{tikzpicture}[
      font=\sffamily\small, >={Stealth[length=2.2mm]},
      root/.style={draw=figdeep, fill=figdeep, text=white, rounded corners=2pt,
                   inner sep=4pt, font=\sffamily\small\bfseries},
      act/.style={draw=figdeep, fill=figfill, rounded corners=2pt, inner sep=4pt,
                  minimum width=19mm, align=center},
      tgt/.style={draw=figdeep!70, fill=figtgt, rounded corners=2pt, inner sep=3pt,
                  align=center, font=\sffamily\footnotesize},
      arr/.style={->, draw=figdeep!85, thick}]
    \node[root] (A) at (0,0) {Intention};
    \node[act] (carry) at (-4.5,-1.5) {CARRY};
    \node[act] (clear) at (-1.5,-1.5) {CLEARANCE};
    \node[act] (pass)  at ( 1.5,-1.5) {PASS};
    \node[act] (shot)  at ( 4.5,-1.5) {SHOT};
    \foreach \n in {carry, clear, pass, shot} \draw[arr] (A.south) -- (\n.north);
    \node[tgt] (Ec) at (-4.5,-3.0) {End point};
    \node[tgt] (R)  at ( 1.5,-3.0) {Receiver};
    \node[tgt] (H)  at (0.1,-4.5) {Height};
    \node[tgt] (Ep) at ( 2.9,-4.5) {End point};
    \draw[arr] (carry.south) -- (Ec.north);
    \draw[arr] (pass.south) -- (R.north);
    \draw[arr] (R.south) -- (H.north);
    \draw[arr] (R.south) -- (Ep.north);
    \path (7.5,0) (-7.5,0);  %
  \end{tikzpicture}
  \vspace{3mm}
  \caption{What the model predicts at a decision point. The intention is one of
  four actions. A carry has an end point. A pass has a receiver, and its height
  and end point are predicted given that receiver. A shot and a clearance have
  no further targets. Each arrow is a conditional distribution.}
  \label{fig:targets}
\end{figure}

The pass end point is where the intended receiver would take the ball: his
location at the decision, moved on by his velocity over the flight time of the
ball, plus a learned correction for passes played ahead of him, such as through
balls. The flight time is the distance divided by a fixed average horizontal
speed of the ball for the height of the pass (18~m/s along the ground, 17~m/s low, 14~m/s high, which spends part of its speed on going up), at
most 1.5~s.

The correction is a gradient-boosted regression (LightGBM
\citep{ke2017lightgbm}, Huber loss), one model for each of the two coordinates.
It reads the geometry of the pass and of the receiver's run, the height of the
pass and whether it is a header. It is fitted on the passes that reached the receiver
directly: the next touch of the ball is his and comes within three seconds. The time limit
removes balls that bounced or rolled on before he reached them, and with them
most of the very long passes. We accept this: on a long ball the receiver
watches the flight and adjusts his run, so the reception shows where the ball
came down rather than where it was aimed. The correction is trained out of fold by
match, so every pass, the failed ones included, gets it from a model that never
saw its match. On these 43\,156 passes it brings the target closer to
where the receiver took the ball: from 5.3~m to 4.8~m on average, and from
3.9~m to 3.5~m in the median. To reproduce the target, follow the step-by-step
description in the repository.\footnote{\notesize \url{https://github.com/andreyshelopugin/WhoIsOnThePitch/tree/main/preprocessing/network_inputs}}

This target is an approximation: the data say whom a pass was meant for, not
the exact spot. The height and the correction are used only to build it; the
model never sees them as input. The end point is almost entirely determined by
the receiver, which is why we model it conditionally on him (\cref{heads_sec}).

The carry end point is where the ball is at the next touch. We split a run with
the ball into separate decisions, since the player can change his mind after
each touch: a carry, a dribble past a defender and the carry after it are
three decisions, each with its own end point.

Two kinds of failed carries need care. The first is a failed dribble: a defender
takes the ball. The point of the tackle is not where the player meant to go: he
wanted to get past the defender and further on. With this point as the target,
the model would learn that dribblers aim to stop in front of a defender;
without these carries it would miss exactly the risky ones, the bias
described above. What we do know is that he wanted to go at least that
far. Such an observation is called censored \citep{kaplan1958nonparametric}. So for
these carries, 151 in all, a forecast that ends before the point of the tackle is penalised, and a longer
one is not (\cref{carry_head_par}). This does not push the model towards endless
carries: on the completed ones, the vast majority, the end point is known, and
there a forecast too long is penalised as much as one too short.

The second is a plain loss of the ball, for example a heavy touch that runs out
of play. Here the data do not say where the player meant to go. A pass has an
annotated receiver even when it fails, a carry has no annotated aim. For these
carries, 6\% of all, the choice to carry still trains the intention, but the end
point is left out. The missing end points could be sampled from the model itself, which we
leave for future work.

We model what the player intended. The data annotates, for every pass, the
teammate it was directed at, independently of whether he received it, so
completed and intercepted passes toward the same teammate carry the same label.
For carries the end point comes from the trajectory. Shots and clearances
have no target beyond the action itself. One could also forecast where a shot
is aimed or where a clearance is sent, but little of the decision lies there:
a shot aims at the goal, and the point of a clearance is to get the ball away,
anywhere. Together with the receiver, height and end point of a pass and the
end point of a carry, the four actions describe the decision on the ball
almost completely. A pass is high ($H=1$) if, by the StatsBomb label, the ball rises above shoulder
level; a pass along the ground or a low one is not ($H=0$). The height is binary for a similar reason: an
intended pass either runs along the ground or is lifted over the players. We do not forecast the
speed of a pass, which would separate, for example, a driven cut-back from a
soft lay-off. Such finer targets need more data than our 35 or so training matches per fold.

\section{Data}\label{data_sec}

We use two independent annotations of all 64 matches of the 2022 FIFA World
Cup, without extra time.\footnote{\notesize Data:\enspace\raisebox{-0.25\height}{\includegraphics[height=2.8mm]{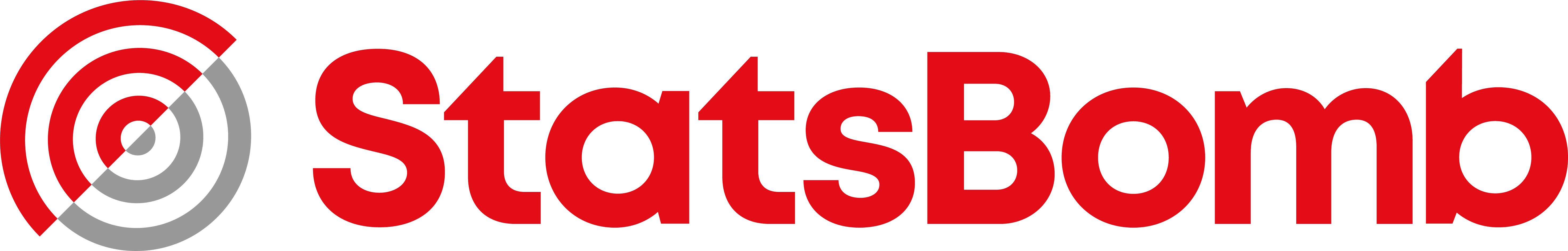}}\quad\raisebox{-0.15\height}{\includegraphics[height=1.8mm]{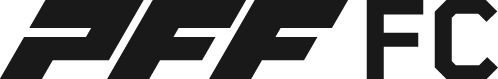}}} PFF FC broadcast tracking and events \citep{pff} tell where every player
is, at 29.97~Hz; each location is repeated in two consecutive frames, so the
effective rate is about 15~Hz. StatsBomb's open event data \citep{statsbomb} tell who
did what and how: the type of every action, the height of every pass and its
recipient, the body part, duels and pressures. With each event StatsBomb also gives a 360
freeze frame: the locations of the players in view (without velocities) and the
area the camera shows. The players in it are anonymous, except the player on the ball and the
goalkeepers; the separate freeze frame of a shot names every player.

The two providers disagree on the action itself at about one decision in ten, and
in places PFF names a different player on the ball. StatsBomb events are, as far as we know, collected
by annotators watching the video, and we trust them more on what happened. So we take the
decisions, their labels and the player on the ball from StatsBomb, the
locations from PFF, and use each source to check the other.

StatsBomb events are processed with our own preprocessor; it fixes a number of small errors in the raw data,
and the details are in the code repository. Two of its steps matter most here.
First, a receipt followed by the player's next action within 0.5~s is merged
with that action: StatsBomb records a first-time pass or shot as a receipt and
an action, but for us it is one touch and one decision. Second, the event types say
plainly whether the player had the ball under control.
A recovery pass, for example, is a
decision: the player recovered the ball and passed it. A duel recovery pass is not:
the ball simply bounced off a challenge. This lets us
keep only the decisions made with the ball under control, and it relabels some
PFF actions: a ball PFF records as a pass can be a clearance or no decision at
all. From these events we build the decision points of \cref{problem_sec}.
Penalties and failed throw-ins are left out, because they are not a choice
between options. So is the ball put out of play for an injured player, which only looks
like a clearance.

PFF sometimes swaps the tracks of two or three teammates for minutes, so the
track of the player on the ball is someone else's. We undo part of these swaps with
StatsBomb: at each decision the track nearest to the StatsBomb point of the action votes for
the actor, and at shots, whose freeze frame names every player, each player votes
for his own track. Where PFF lost the actor, we place him at his point in the 360
frame. Some swaps off the ball surely remain. PFF also keeps players who are sent off or injured, so we take the players on the pitch from StatsBomb.

From StatsBomb we take the action, the set-piece type, the intended receiver
(from PFF where StatsBomb names none; about 5.5\% of the passes have no known
receiver in either), the height of the pass, the end point of a carry, and, as inputs, the height of
the incoming pass, whether it was a header, and where the ball was at the
previous event. All attacks are turned the same way.

In ten matches the PFF tracking is broken beyond repair: it disagrees with
PFF's own event locations for most players off camera, and locations jump
implausibly. We exclude these matches. The remaining 54
are split by whole matches: 44 for training and evaluation by cross-validation,
and ten for test. The split was drawn once, before any experiment, as the most
balanced among many random splits in the share of each intention and in the
strength of the teams. Decision points without video, with a blind frame or
with a broken frame are dropped, about one in ten, evenly across the parts. We
do not reweight the rest: a model in use also sees only what the camera shows.
\Cref{tab:counts} gives the sizes. All choices of the model were made by
cross-validation on the 44 matches (\cref{eval_sec}); the ten test matches were
opened once, for the fixed model.

\begin{table}[t]
  \centering
  \caption{Size of the data after the exclusions. A pass can have an end point
  but no known receiver, and a carry whose end is unknown keeps its label.}
  \label{tab:counts}
  \small
  \tabstyle\rowcolors{2}{white}{tabzebra}
  \begin{tabularx}{\linewidth}{XJrIr}
    \rowcolor{tabhead}\hc{} & \hc{Cross-validation} & \hc{Test} \\
    Matches                      & 44       & 10 \\
    Decision points              & 69\,927  & 16\,419 \\
    \quad passes                 & 37\,348  & 8\,738 \\
    \quad carries                & 30\,162  & 7\,118 \\
    \quad clearances             & 1\,587   & 362 \\
    \quad shots                  & 830      & 201 \\
    Decision points at set pieces & 1\,848  & 408 \\
    \quad throw-ins             & 905      & 199 \\
    \quad free kicks            & 618      & 131 \\
    \quad corners               & 182      & 49 \\
    \quad goal kicks            & 119      & 28 \\
    \quad kick-offs             & 24       & 1 \\
    Passes with a receiver       & 35\,284  & 8\,258 \\
    Passes with an end point     & 36\,965  & 8\,636 \\
    Carries with an end point    & 28\,362  & 6\,700 \\
  \end{tabularx}
\end{table}

\enlargethispage{2\baselineskip}
\paragraph{Leakage control.} Every input at a decision is built only from
frames at or before it. The model sees the tracking only up to the last frame
0.2~s before the StatsBomb time of the action: an annotator often marks the
action a little after the kick, when the ball already moves and the receiver
has started his run, and a player reacts to a pass only after about 0.2~s.
The tracking is cleaned only backwards in time: implausible jumps are marked
unseen, and short gaps are bridged only when they close before the decision.
The providers' pressure annotations are not used: an annotator sets them
already knowing how the action ended. In an early model they were suspiciously strong features for that reason alone.
Velocities are backward differences, and the provider's smoothed coordinates
are not used, because the smoothing is bidirectional.
The code of every preprocessing step is available online.\footnote{\notesize \url{https://github.com/andreyshelopugin/WhoIsOnThePitch/tree/main/preprocessing}}

\subsection{Off-Camera Estimates}\label{leak_sec}

The broadcast camera follows the ball, so only 62.4\% of the players
are in frame at the moment of a decision. For the
others the provider ships estimated locations. These estimates look into the
future. A player who comes back into view 0.2~s later is already
placed within about 0.3~m of the point where he reappears
(\cref{tab:leak}). An estimate built from the past alone could not know this.

\begin{table}[H]
  \centering
  \caption{How far the provider's estimate of an unseen player lies from where
  he reappears and from where he was last seen. Players who at the moment of a
  decision had been off camera for at least 10~s, grouped by how soon they
  came back into view; median distances.}
  \label{tab:leak}
  \small
  \tabstyle\rowcolors{2}{white}{tabzebra}
  \begin{tabularx}{\linewidth}{>{\centering\arraybackslash}XJrIrIrIr}
    \rowcolor{tabhead}\multicolumn{1}{c}{\hc{Back in view after}} & \hc{Players} & \hc{Off camera for, s} & \hc{To reappearance, m} & \hc{To last sighting, m} \\
    under 0.2~s   &   3\,386 & 22.3 &  0.31 & 17.3 \\
    0.2 to 1~s    &  17\,889 & 22.9 &  1.57 & 17.4 \\
    1 to 5~s      &  67\,847 & 23.4 &  4.22 & 17.2 \\
    5 to 30~s     & 128\,939 & 27.4 &  9.92 & 15.7 \\
    over 30~s     & 113\,667 & 51.8 & 14.52 & 15.1 \\
  \end{tabularx}
\end{table}

We therefore never use these estimates as input. Each unseen player stands at
his last observed location, with a note of how long ago that was (\cref{encoder_sec}). A reference model that does read the estimates
(\vPff) measures what the leak is worth.

\section{Method}\label{method_sec}

\begin{figure}[t]
  \centering
  \definecolor{figdeep}{RGB}{214,96,20}
  \definecolor{figfill}{RGB}{255,236,179}
  \definecolor{figtgt}{RGB}{253,214,186}
  \definecolor{figgrey}{RGB}{236,236,236}
  \resizebox{\textwidth}{!}{%
  \begin{tikzpicture}[
      font=\sffamily\footnotesize, >={Stealth[length=2mm]},
      box/.style={draw=figdeep, fill=figfill, rounded corners=2pt, inner sep=3pt,
                  minimum height=8mm, align=center, text width=22mm},
      inp/.style={draw=gray!70, fill=figgrey, rounded corners=2pt, inner sep=3pt,
                  minimum height=8mm, align=center, text width=22mm},
      head/.style={draw=figdeep!70, fill=figtgt, rounded corners=2pt, inner sep=2pt,
                   minimum height=6mm, align=center, text width=25mm},
      arr/.style={->, draw=figdeep!85, thick},
      dsh/.style={->, draw=gray!60!black, thick, dashed}]
    \node[inp] (trk) at (0,-2.2) {Tracking, last 2\,s\\22 players};
    \node[inp] (ctx) at (0,0) {Moment context};
    \node[box] (gru) at (3.1,-2.2) {Player encoder\\(GRU, shared)};
    \node[box] (gph) at (6.0,-2.2) {Interaction\\(transformer)};
    \node[box] (att) at (8.9,-2.2) {Attention\\of the actor};
    \node[box] (scn) at (8.9,0) {Scene vector $s$};
    \draw[arr] (trk) -- (gru);
    \draw[arr] (gru) -- (gph);
    \draw[arr] (gph) -- node[above,font=\sffamily\scriptsize]{$h_j$} (att);
    \draw[arr] (att) -- (scn);
    \draw[arr] (ctx) -- (scn);
    \node[head] (hi) at (14.2,  2.0) {Intention};
    \node[head] (hr) at (14.2, -0.4) {Receiver};
    \node[head] (hh) at (14.2, -1.6) {Height};
    \node[head] (hp) at (14.2, -2.8) {Pass end point};
    \node[head] (hc) at (14.2,  0.8) {Carry end point};
    \foreach \h in {hi,hr,hh,hp,hc} \draw[arr] (scn.east) -- (\h.west);
    \definecolor{cmate}{RGB}{110,70,200}
    \draw[draw=cmate, thick, rounded corners=12pt] (gph.south) -- (6.0,-3.7) -- node[below,font=\sffamily\scriptsize,text=cmate]{states of the teammates} (10.8,-3.7);
    \foreach \h in {hr,hh,hp} \draw[->, draw=cmate, thick] (10.8,-3.7) to[out=0,in=180] ([yshift=-0.12cm]\h.west);
    \definecolor{cstyle}{HTML}{F0287F}\definecolor{cair}{HTML}{00A6F0}\definecolor{cepv}{HTML}{12B05A}
    \node[draw=cstyle, fill=cstyle!30, rounded corners=2pt, text width=19mm, align=center, minimum height=9mm] (dst) at (18.6, 1.6) {Playing style};
    \node[draw=cair, fill=cair!30, rounded corners=2pt, text width=19mm, align=center, minimum height=9mm] (dai) at (18.6,-2.2) {Aerial};
    \node[draw=cepv, fill=cepv!30, rounded corners=2pt, text width=19mm, align=center, minimum height=9mm] (dep) at (18.6,-0.3) {EPV metrics};
    \node[font=\sffamily\scriptsize, align=center] at (18.6, 2.7) {Player descriptors};
    \foreach \h/\dy in {hi/0.10,hr/0.10,hh/0.10,hp/0.10,hc/0.10} \draw[->, dashed, thick, draw=cstyle] (dst.west) -- ([yshift=\dy cm]\h.east);
    \foreach \h in {hr,hh} \draw[->, dashed, thick, draw=cair] (dai.west) -- (\h.east);
    \foreach \h/\dy in {hr/-0.10,hh/-0.10,hp/-0.10,hc/-0.10} \draw[->, dashed, thick, draw=cepv] (dep.west) -- ([yshift=\dy cm]\h.east);
  \end{tikzpicture}}
  \caption{The encoder (left) sees locations and movement only;
  it does not know who the players are. The descriptors are added
  inside the heads, and each head gets its own set of them (\cref{tab:routes}). The receiver head scores every teammate by
  his own state. The height and pass end-point heads are computed for the chosen receiver: they read the state of the teammate the pass is for, so they depend on the receiver, as in \cref{fig:targets}; we draw them side by side to keep the figure simple.}
  \label{fig:arch}
\end{figure}
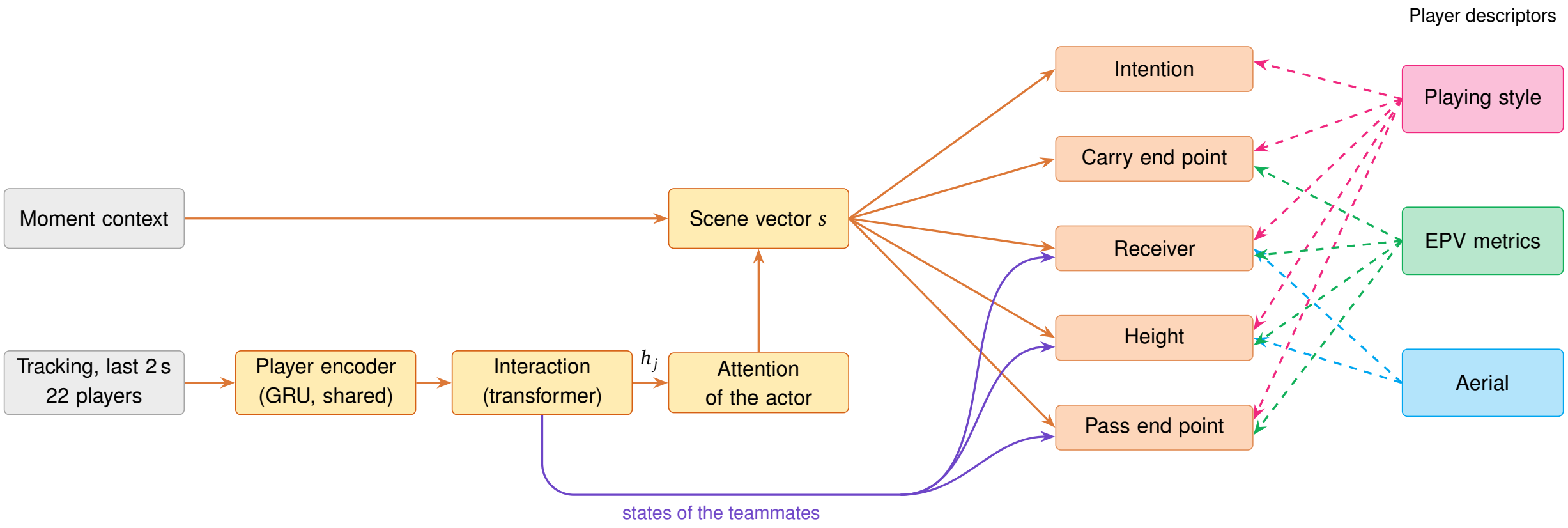

The network (\cref{fig:arch}) reads the last two seconds of tracking and the
context of the moment, builds from them a state for each player and a vector
for the whole scene, and from these five heads forecast the action, the
receiver, the height of the pass and the end points of the pass and of the
carry.

\subsection{Scene Encoder}\label{encoder_sec}

\paragraph{Input.} The input is the last two seconds before the decision. Of
their 60 frames we take every second one, 30 in all, since half of the
provider's frames repeat the previous one. It covers all 22 players. For each player and frame the input has the same five
parts: a location, the location relative to the actor, a velocity, a flag that says
whether he is seen, and the time since he was last seen. Their values differ
for seen and unseen players:
\begin{itemize}[leftmargin=1.8em]
  \item \emph{Seen}: his tracked location, and his velocity from this frame and
  the one before. The time since he was last seen is zero.
  \item \emph{Not seen now, but seen earlier in the half}, in one of two ways:
  \begin{itemize}
    \item \emph{lost during the two seconds of the input}: he keeps moving at
    his last velocity for at most one second, then stands still. The time since he was last seen
    grows with each frame;
    \item \emph{lost before them}: he stands where the camera last saw him,
    however long ago, and his velocity at that moment is kept as an input. The
    time since he was last seen is capped at ten seconds: beyond that the
    model only knows that the location is old.
  \end{itemize}
  \item \emph{Never seen in the half}: location and velocity are zero, and the
  time since he was last seen is set to ten seconds.
\end{itemize}

\newpage

\paragraph{Players.} Each frame of a player's track first goes through one linear
layer with a GELU activation~\citep{hendrycks2016gelu}, which turns its inputs into a vector of width
128, and then the sequence of these vectors goes through a two-layer GRU~\cite{cho2014learning}, a lighter variant of the
LSTM~\cite{hochreiter1997long}. The GRU is the same for every player. Its last state is projected
and passed through two transformer layers over the players
\citep{vaswani2017attention}: by self-attention every player's vector takes in
those of the others, four attention heads of width 128, so that it carries the scene around him. This is a graph attention
network \citep{velickovic2018graph} on the complete graph of the players: each
player attends to all the others, and the network learns whom to look at. The
result is the player state $h_j$. The order in which the players are given does
not matter. Every player goes through the same encoder, the actor gathers the
others by attention, which is a weighted sum, and the receiver head compares
teammates by a softmax. The network knows a player only by his track and three
flags: his team, whether he is the actor and whether he is the goalkeeper.

\paragraph{Scene.} The actor then looks at all players through attention. The
weights depend on the player states and on where each player is relative
to the actor, whether he is seen, and which team he is on. The result is joined
with the actor's own state and with the context of the moment: open play or a set
piece; the time since the previous action, where it was, and whether it was by the
same team and the same player; how the incoming pass arrived (along the ground,
low, high, or as a header); and the difference in the number of players on the
pitch. The score and the minute are not read. One more layer gives the scene
vector $s$. All hidden layers have width 128.

\subsection{Prediction Heads}\label{heads_sec}

Each head answers one question about the decision.

\paragraph{Intention.} Which of the four actions the player takes, by a softmax. It also
reads how long the current possession has lasted and how it began.

\paragraph{Receiver.} The scene vector becomes
a query, $q=W_q s$. Each teammate $j$ gets a key,
$k_j = W_k h_j + W_r\, g(\rho_j)$, built from two parts: his state $h_j$, which sums up how
he and the players around him moved over the last two seconds, and
$\rho_j$, his location relative to the actor at the decision and whether he is
seen, which first goes through a small layer $g$ with a GELU activation.
His score is $\langle q, k_j\rangle/\sqrt{d}$, with $d=128$ the width of the vectors, and a softmax over the teammates
turns the scores into probabilities.

\paragraph{Height.} A binary head that reads the
scene vector and the key $k_j$ of the intended receiver.

\paragraph{Pass end point.} The end point depends on
who the pass is for, so the head gives one bivariate Gaussian per teammate,
centred relative to where he stands, with scales of at least 1~m. A player
aims a pass into an area rather than at an exact spot, and the spread of the
Gaussian stands for that area. The head reads the scene vector and the key
$k_j$. For a pass with end point $E_p$ and intended receiver $R$ the loss is
\begin{equation}
\mathcal{L}_{\mathrm{pass}}=
\begin{cases}
-\log \mathcal{N}\!\big(E_p;\,\mu_R,\Sigma_R\big), & R \text{ known},\\[4pt]
-\log \sum_{j} p(R=j\mid s)\,\mathcal{N}\!\big(E_p;\,\mu_j,\Sigma_j\big), & R \text{ unknown}.
\end{cases}
\label{eq:pass_mixture}
\end{equation}
When the receiver is unknown, the loss is that of a mixture density
network~\citep{bishop1994mdn}: the end point only has to be explained by some
teammate, weighted by the probability that the pass is for him, $p(R=j\mid s)$,
taken from the receiver head. At test time the
error is measured at the centre for the most likely receiver.

The pass end point head reads the scene vector and the keys, but its loss does
not flow back into them. In an early version it did, and the receiver and the
intention trained clearly worse; once we stopped it, along with other fixes,
they recovered. We think the reason is our own target: we had to construct the
end point, the construction is crude (\cref{problem_sec}), and the data behind it are
noisy. This noise disturbed the shared layers and the receiver keys.

\paragraph{Carry end point.}\label{carry_head_par} Our \act{carry} class also
holds every reception after which the player keeps the ball
(\cref{problem_sec}). So most carries are just a first touch: the player takes
the ball and turns, steps aside or shields it, and the ball stops a metre or so
from him, in any direction; if he simply stops it, the carry has zero length.
The rest are real runs with the ball, and a long run almost always goes
forward. We first forecast the end of a carry with one Gaussian in metres, as
for a pass, and it shrank the long carries towards the short ones. In simple
terms, a Gaussian is an ellipse, symmetric about its centre: stretched forward,
it stretches backward just as far. The carries need an egg shape instead: the blunt end
at the player's feet for the first touches, the pointed end reaching ahead of
him for the runs. So the head describes a carry by how far and in which direction it goes.
It reads $s$ and gives a polar distribution: the length $L$ is log-normal, and
the direction $\theta$ follows a von Mises distribution
\citep{mardia2000directional} whose concentration grows with the length. In the
plane of the end point the density is
\begin{equation}
p(E_c) = \frac{p(\log L)\; p(\theta \mid L)}{L^2},
\label{eq:polar}
\end{equation}
so its log-likelihood is comparable with that of a Gaussian. A carry of zero
length has no direction, and only its length enters the loss. A failed
dribble is censored (\cref{problem_sec}): its length enters as $\log P(L \ge l)$. The point forecast is the median length
along the mean direction.

\paragraph{Weighted loss.} The loss is a weighted sum of the intention cross-entropy and,
where the label exists, the receiver and height cross-entropies and the two
end-point negative log-likelihoods. The intention, the receiver and the pass end
point have weight 1, the height and the carry end point 0.5: the two main
decisions count fully, and the pass end point reaches only its own head. A head
without a label at a decision simply adds nothing there, so every decision
still trains the intention.

\subsection{Late Fusion of Player Descriptors}\label{fusion_sec}

Our first version gave the descriptors of every player to the player encoder
(early fusion). It was worse on every head than the same network without
descriptors: with a few dozen training matches, the encoder learned to recognise
individual players instead of what their descriptors mean. So the encoder and
the scene vector stay free of identity, and the descriptors enter only inside
the heads.

Each head $m$ has two small weight matrices. $U_m$ maps the descriptors of the
player on the ball and adds the result to the scene vector. $V_m$ maps the
descriptors of teammate $j$ and adds the result to his key $k_j$:
\begin{equation}
s^{(m)} = s + U_m\, d^{(m)}_{\mathrm{actor}}, \qquad
k_j^{(m)} = k_j + V_m\, d^{(m)}_{j}.
\label{eq:late_fusion}
\end{equation}
The head then works as before on $s^{(m)}$ and $k_j^{(m)}$. In words, the scene
says what is happening, and the descriptors shift it by who is involved. The
intention and the carry end point concern only the player on the ball, so they
use only $U_m$. The receiver and the height depend also on who the teammate is,
so they use both. The pass end point uses only $U_m$: we build its target from
where the receiver is and how he moves, not from who he is. Each head reads
only the descriptors that matter for its decision (\cref{tab:routes}). $U_m$ and
$V_m$ start at zero, so training starts from the network without descriptors,
and everything is trained together from scratch.

The scheme extends naturally to the opponents: a third matrix would map the
descriptors of a defender and add them in the same way. We tried this for the
nearest opponent, and his defensive descriptors did not help
(\cref{res_negative_sec}), so the final model has only $U_m$ and $V_m$.

\subsection{Player Descriptors}\label{descriptors_sec}

The descriptors capture a player as he was before the World Cup. Every one of
them is computed from data recorded before the tournament began on 20 November
2022, so nothing from the matches we forecast enters them. National teams play
too few matches for this, so the descriptors are built from the players' club
football. The one exception is height, which comes from the player's profile
rather than from his matches. They fall into three groups, eight descriptors in all. We started from a wider
set of descriptors, among them the ratings of the FIFA video game, and dropped
those that did not help (\cref{res_negative_sec}); below we name what the final
model reads.

The final set is small, but we did not plan it that way. We added descriptors
one by one and kept a descriptor only if cross-validation showed a gain; most
did not pass. In hindsight this is not surprising. With a few dozen matches, a
long vector of descriptors becomes a fingerprint of each player, and the network can memorise the players instead of learning what the descriptors mean.

\paragraph{Playing style.} Here what matters is how often a player does something, not
how well: we count the dribbles he attempts, not those that succeed, since the
forecast is about what he will try. We first computed over forty such rates,
from passes and shots to tackles and fouls. The model reads three: dribbles per
60 minutes with the ball in play (all rates below are counted the same way), the
share of possessions he carries rather than passes, and the turnovers per pass.

\paragraph{Aerial ability.} An aerial duel rating (ADR), an improved version of our
Glicko-2 rating of duels \citep{shelopugin2023evaluating,glickman2012example}.
Each aerial duel is treated as a game between the players who contest it. A
won duel raises the rating, and a win against a strong opponent raises it
more. A new player
starts from a rating set by his position and height, so a player with few
duels is rated mostly by these. Next to the rating we keep the player's
height and his rate of offensive aerial duels per 60 minutes: how often his team
plays the ball to him in the air. Both tell the model how much the rating is
worth: a rating built on few duels says little. 

\paragraph{EPV metrics.} How much a player's actions improve his team's chances,
measured with our expected possession value (EPV) model
\citep{shelopugin2026expected}. For each pass and each carry we take the change
in EPV it brings. It can be negative even when the pass is accurate, for
example a safe but ineffective pass when a better option was open. When the ball is lost, a penalty is
added. The sum is the reward of the action, and it is turned into a rate like
the style rates. We tried several versions: the total reward over all actions,
and the reward of accurate passes kept apart from the losses. The two that
helped, and that the model reads, are the rewards of his passes and of his
carries. In hindsight this is natural: two simple numbers that say how much a
player gains with the ball when he passes it and when he carries it.

\paragraph{Shrinkage of the rates.} A rate measured over few minutes is mostly
noise: a squad player with two good matches would look like a star. So each
rate is shrunk by empirical Bayes \citep{efron1975data}, from the last club
season that ended before the World Cup. A player's rate is pulled towards a
prior mean: the mean of his position group in his league. There are six position
groups: goalkeepers; centre-backs; full-backs and wing-backs; central and
defensive midfielders; attacking midfielders and wingers; forwards. The prior also
depends on how much he played, since a player who hardly plays is not an
average player: at 100--300 minutes the pass and carry rewards of such players are
about 10\% of the league mean. The less he played, the stronger the pull. The
strength of the pull is set per metric and position group, from how well
random halves of each player's season agree. We keep every player, with no
threshold on minutes played: a player with a short season is described mostly
by the prior, a regular mostly by his own record.

The carry share is a share of his possessions, not a rate per minute. It is
measured against his own league, in the same areas of the pitch, and pulled
towards the average player when he has few possessions. Descriptors are standardised over the 677 players of the tournament.
A missing descriptor is filled with a value typical of the player's position:
the median for a style rate, a value a little below the middle for a measure of
quality. A goalkeeper flag for
every player enters the scene encoder.

\subsection{Which Head Reads Which Descriptor}\label{routes_sec}

\Cref{tab:routes} shows the routes. They follow the decision each head makes,
and we checked them only in part. Each block of descriptors was removed as a
whole (\cref{tab:ablations}), the EPV metrics were tried in the intention
head and did not help there, and the style of the
teammates was dropped (\cref{res_negative_sec}). The route of each single descriptor within a block was not tested
separately.
The style of the player on the ball goes where his own choice is made: dribbles
and the carry share to the intention and the carry end point, the turnovers per
pass to the intention and the three pass heads. The aerial descriptors go only
to the receiver and height heads. The pass reward
goes to the passer and to the teammates in the receiver head; the carry reward
to the teammates and to the carry of the player on the ball. 

\begin{table}[H]
  \centering
  \caption{Which player descriptors each prediction reads: those of the player
  on the ball, and those of each teammate who could receive the pass.
  Descriptors tested and removed are listed in \cref{res_negative_sec}.}
  \label{tab:routes}
  \small
  \tabstyle
  \setlength{\tabcolsep}{3pt}\begin{tabularx}{\linewidth}{>{\raggedright\arraybackslash}p{3.3cm}!{\color{gray!60}\vrule width 1pt}Y!{\color{gray!55}\vrule width 0.5pt}Y!{\color{gray!55}\vrule width 0.5pt}Y!{\color{gray!55}\vrule width 0.5pt}Y!{\color{gray!55}\vrule width 0.5pt}Y!{\color{gray!60}\vrule width 1pt}Y!{\color{gray!55}\vrule width 0.5pt}Y}
    \rowcolor{tabhead}\multicolumn{1}{l!{\color{white}\vrule width 1pt}}{\hc{}} & \multicolumn{5}{c!{\color{white}\vrule width 1pt}}{\hc{Player on the ball}} & \multicolumn{2}{c}{\hc{Teammate}} \\
    \cellcolor{tabhead}\hc{Descriptor} & \cellcolor{tabhead}\hc{Action} & \cellcolor{tabhead}\hc{Receiver} & \cellcolor{tabhead}\hc{Height} & \cellcolor{tabhead}\hc{Pass end} & \cellcolor{tabhead}\hc{Carry end} & \cellcolor{tabhead}\hc{Receiver} & \cellcolor{tabhead}\hc{Height} \\
    \rowcolor{tstyle!7}\textcolor{tstyle!80!black}{Dribbles} & \textcolor{tstyle}{\large$\bullet$} &  &  &  & \textcolor{tstyle}{\large$\bullet$} &  &  \\
    \arrayrulecolor{gray!45}\specialrule{0.5pt}{0pt}{0pt}\arrayrulecolor{tabhead}
    \rowcolor{tstyle!7}\textcolor{tstyle!80!black}{Carry share} & \textcolor{tstyle}{\large$\bullet$} &  &  &  & \textcolor{tstyle}{\large$\bullet$} &  &  \\
    \arrayrulecolor{gray!45}\specialrule{0.5pt}{0pt}{0pt}\arrayrulecolor{tabhead}
    \rowcolor{tstyle!7}\textcolor{tstyle!80!black}{Turnovers per pass} & \textcolor{tstyle}{\large$\bullet$} & \textcolor{tstyle}{\large$\bullet$} & \textcolor{tstyle}{\large$\bullet$} & \textcolor{tstyle}{\large$\bullet$} &  &  &  \\
    \arrayrulecolor{gray!60}\specialrule{1pt}{0pt}{0pt}\arrayrulecolor{tabhead}
    \rowcolor{tair!10}\textcolor{tair!80!black}{Aerial duel rating} &  &  &  &  &  & \textcolor{tair}{\large$\bullet$} & \textcolor{tair}{\large$\bullet$} \\
    \arrayrulecolor{gray!45}\specialrule{0.5pt}{0pt}{0pt}\arrayrulecolor{tabhead}
    \rowcolor{tair!10}\textcolor{tair!80!black}{Height} &  &  &  &  &  & \textcolor{tair}{\large$\bullet$} & \textcolor{tair}{\large$\bullet$} \\
    \arrayrulecolor{gray!45}\specialrule{0.5pt}{0pt}{0pt}\arrayrulecolor{tabhead}
    \rowcolor{tair!10}\textcolor{tair!80!black}{Offensive aerial duels} &  &  &  &  &  & \textcolor{tair}{\large$\bullet$} & \textcolor{tair}{\large$\bullet$} \\
    \arrayrulecolor{gray!60}\specialrule{1pt}{0pt}{0pt}\arrayrulecolor{tabhead}
    \rowcolor{tepv!11}\textcolor{tepv!80!black}{Pass reward} &  & \textcolor{tepv}{\large$\bullet$} & \textcolor{tepv}{\large$\bullet$} & \textcolor{tepv}{\large$\bullet$} &  & \textcolor{tepv}{\large$\bullet$} &  \\
    \arrayrulecolor{gray!45}\specialrule{0.5pt}{0pt}{0pt}\arrayrulecolor{tabhead}
    \rowcolor{tepv!11}\textcolor{tepv!80!black}{Carry reward} &  &  &  &  & \textcolor{tepv}{\large$\bullet$} & \textcolor{tepv}{\large$\bullet$} &  \\
  \end{tabularx}
\end{table}

\section{Evaluation Protocol}\label{eval_sec}

We compare four inputs. The network and the training are
the same for all four:
\begin{itemize}
  \item \vVis: unseen players are masked out;
  \item \vLast: an unseen player stands where he was last seen;
  \item \vPff: an unseen player takes the provider's estimate, a reference only;
  \item \vLate: the \vLast{} input plus the player descriptors.
\end{itemize}

We train with AdamW \citep{kingma2015adam,loshchilov2019adamw}, learning rate $10^{-3}$, weight decay $10^{-4}$, batches
of 256, for a fixed 15 epochs, and average the weights of the last three
(stochastic weight averaging~\citep{izmailov2018swa}). There is no early stopping. The descriptor maps use dropout~\citep{srivastava2014dropout} of 0.1.

All choices (the descriptors, their routes, the loss weights, the learning rate
and the weight decay) were made by five-fold cross-validation over the 44
training and evaluation matches, split by whole matches.  Each variant is run with two or
three seeds, and the loss of each decision is averaged over the seeds. To
compare two variants we resample the matches (paired bootstrap~\citep{efron1979bootstrap},
5\,000 draws) and give a 95\% interval for the difference, and count in how many
matches the first variant is better. We report the same
comparison on two slices: decisions whose players the fold's model saw in
training, and those where the player on the ball never had the ball in its
training matches (17.6\% of the decisions).

Training is not deterministic, even with a fixed seed, so the size of the effect
varies a little from run to run. For the main comparison, the descriptors
against none, we therefore average ten runs: three on the first build of the
data and seven on a rebuild from scratch. The intention and the receiver
improve in every one of them.

The ten test matches were opened once, for the fixed model. We do not retrain
on all 44 matches: the five fold models of each seed are applied to the test
matches and their forecasts averaged.

The two main scores are the intention log-loss over the four classes and the
receiver log-loss over the teammates. We also report the height
log-loss, the negative log-likelihood of the pass end point, and the error of
the carry end point in metres. Lower is better for all of them.
We also give the accuracy and the macro-F1 of the intention, and the share of
passes where the most likely receiver is the actual one (top-1).

We compare the networks with simple baselines trained on the same folds
(\cref{tab:plain}). For the intention these are the
class frequencies and a logistic regression on the location of the player, the
distances to the three nearest opponents in view, and what happened just before
(the previous action, its team and player, the restart, the incoming ball). For the
receiver they are the nearest teammate and a conditional logit
\citep{mcfadden1974conditional}: a linear score for every teammate and a softmax
over the teammates of the same pass. The score takes the distance to the
teammate, how far forward he is, the distance from him to the nearest opponent,
and whether he is in view.

\section{Results}\label{exp_sec}

\subsection{Main Results: Last Seen, Leaked Estimates and Descriptors}\label{res_state_sec}

The three inputs differ only in where the unseen players stand
(\cref{tab:main,tab:pairs}). For the receiver, \vVis{} is the worst and \vPff{}
the best, but the leaked estimates look into the future. \vLast{} does not: it
beats \vVis{} in 43 of the 44 matches and closes about two fifths of the gap
between the two. The rest of the gap is what knowing the future is worth. The same order holds for the
height and the pass end point. For the intention the inputs differ far less: the
choice of action seems to depend mostly on the players near the ball, who are
almost always in view.

\begin{table}[H]
  \centering
  \caption{Cross-validation losses, two training seeds, on
  the same decisions for every input. Lower is better in every column. Pass end
  is a negative log-likelihood, so it can be below zero; carry end is the
  error in metres. \vPff{} reads the provider's
  estimates, which look into the future.}
  \label{tab:main}
  \small
  \tabstyle\rowcolors{2}{white}{tabzebra}
  \begin{tabularx}{\linewidth}{XJcIcIcIcIc}
    \rowcolor{tabhead}\hc{Input} & \hc{Intention} & \hc{Receiver} & \hc{Height} & \hc{Pass end} & \hc{Carry end, m} \\
    \vVis{}             & 0.3155 & 1.2085 & 0.2048 & $-0.857$ & 4.677 \\
    \vLast{}            & 0.3127 & 1.1469 & 0.1972 & \textbf{\textminus{}0.957} & 4.676 \\
    \textbf{\vLate{}}   & \textbf{0.3092} & \textbf{1.1353} & \textbf{0.1956} & $-0.947$ & \textbf{4.665} \\
    \specialrule{0.5pt}{0pt}{0pt}
    \textcolor{gray}{\vPff{}} & \textcolor{gray}{0.3111} & \textcolor{gray}{1.0650} & \textcolor{gray}{0.1825} & \textcolor{gray}{$-1.356$} & \textcolor{gray}{4.635} \\
  \end{tabularx}
\end{table}

Adding the player descriptors to \vLast{} improves both main heads
(\cref{tab:main,tab:pairs}). Over ten training runs, the intention gets better in 36 of the 44 matches
and the receiver in 32, and both intervals exclude zero. Both
improve even for players the model never saw in training, again with
intervals that exclude zero. The pass height and the carry
end point improve too, with intervals that exclude zero. The pass end
point gets slightly worse, the one cost of the descriptors, and it is also the
head that varies most from run to run (\cref{limits_sec}).

The ten test matches agree. With the descriptors the intention
is better in all ten matches and the receiver in seven, and both intervals
exclude zero. The height and the carry end point move the right way within
noise, and the pass end point is slightly worse. Few test decisions have
a player the models never saw, too few for their own interval, but there the
receiver gains about as much as in cross-validation.

\begin{table}[H]
  \centering
  \caption{The networks against simple baselines, in cross-validation. The
  networks are the mean of ten training runs. Logistic regression and
  conditional logit are linear models on a few simple features
  (\cref{eval_sec}). Nearest teammate gives no probabilities, so it has no
  log-loss.}
  \label{tab:plain}
  \small
  \tabstyle\rowcolors{2}{white}{tabzebra}
  \begin{tabularx}{\linewidth}{XJcIcIcJXJcIc}
    \rowcolor{tabhead}\hc{Intention} & \hc{Log-loss} & \hc{Accuracy} & \hc{Macro-F1} & \hc{Receiver} & \hc{Log-loss} & \hc{Top-1} \\
    \textit{Class frequencies}   & 0.840 & 52.5\% & 0.17 & \textit{Uniform}          & 2.302 & 10.0\% \\
    \textit{Logistic regression} & 0.431 & 81.9\% & 0.68 & \textit{Nearest teammate} & --    & 27.2\% \\
                        &       &         &      & \textit{Conditional logit} & 1.825 & 37.7\% \\
    \vLast{}            & 0.315 & 86.3\% & 0.770 & \vLast{}         & 1.145 & 60.6\% \\
    \textbf{\vLate{}}   & \textbf{0.311} & \textbf{86.6\%} & \textbf{0.774} & \textbf{\vLate{}} & \textbf{1.135} & \textbf{60.9\%} \\
  \end{tabularx}
\end{table}

Both networks are far ahead of the simple baselines (\cref{tab:plain}), and most of
what they know comes from the scene. The descriptors add
a little to both the accuracy and the top-1, and both intervals exclude zero.

\begin{table}[H]
  \centering
  \caption{Paired differences on the 44 cross-validation matches, 95\%
  bootstrap intervals by match. The first pair is the mean of ten training
  runs (three in one build of the data and seven in a rebuild from
  scratch, \cref{eval_sec}); the other pairs, of two seeds. Negative is better for the first
  variant.}
  \label{tab:pairs}
  \small
  \tabstyle
  \begin{tabularx}{\linewidth}{XJlIcIc}
    \rowcolor{tabhead}\hc{Pair} & \hc{Head} & \hc{Difference [95\% interval]} & \hc{Matches better} \\
    \rowcolor{tabzebra}\vLate{} & intention & $-0.0033\ [-0.0043, -0.0022]$ & 36/44 \\
    \rowcolor{tabzebra}$-$ \vLast{} & receiver & $-0.0097\ [-0.0141, -0.0055]$ & 32/44 \\
    \rowcolor{tabzebra} & height & $-0.0028\ [-0.0042, -0.0014]$ & 31/44 \\
    \rowcolor{tabzebra} & pass end & $+0.0045\ [+0.0004, +0.0088]$ & 13/44 \\
    \rowcolor{tabzebra} & carry end, m & $-0.010\ [-0.016, -0.004]$ & 31/44 \\
    \vLast{} $-$ \vVis{} & intention & $-0.0028\ [-0.0045, -0.0012]$ & 29/44 \\
     & receiver & $-0.0616\ [-0.0697, -0.0535]$ & 43/44 \\
     & height & $-0.0077\ [-0.0104, -0.0050]$ & 34/44 \\
     & pass end & $-0.099\ [-0.118, -0.079]$ & 41/44 \\
    \rowcolor{tabzebra}\vPff{} $-$ \vLast{} & intention & $-0.0016\ [-0.0032, -0.0000]$ & 31/44 \\
    \rowcolor{tabzebra} & receiver & $-0.0819\ [-0.0931, -0.0709]$ & 44/44 \\
    \rowcolor{tabzebra} & height & $-0.0147\ [-0.0180, -0.0111]$ & 42/44 \\
    \rowcolor{tabzebra} & pass end & $-0.399\ [-0.450, -0.347]$ & 43/44 \\
  \end{tabularx}
\end{table}

\subsection{Which Descriptors Help}\label{res_players_sec}

To see what each block of descriptors adds, we retrained the model without
each block of descriptors (\cref{tab:ablations}), with three seeds and the
same five folds. Each block helps where it is routed. Without the style of the
player on the ball, the intention and the pass end point get worse. Without
the aerial descriptors, the receiver, the height and, slightly, the intention
get worse; the pass end point improves a little, the one cost we see. The pass end point is the least stable head overall, here and across seeds; we return to why in \cref{limits_sec}. Without
the EPV metrics, the receiver gets worse, and the gain is largest
for players the model has not seen: on their decisions both the receiver and
the pass end point get clearly worse.

\begin{table}[H]
  \centering
  \caption{Retraining without one block of descriptors: change in
  cross-validated log-loss, without the block minus the final
  model, mean of three seeds (positive: the block helps), 95\% bootstrap
  intervals by match. Bold: the interval excludes zero.}
  \label{tab:ablations}
  \small
  \tabstyle
  \begin{tabularx}{\linewidth}{XJcIcIcIc}
    \rowcolor{tabhead}\hc{Without} & \hc{Intention} & \hc{Receiver} & \hc{Height} & \hc{Pass end NLL} \\
    Playing style & \textbf{+0.0031} & $+0.0008$ & $-0.0009$ & \textbf{+0.0151} \\[-3.5pt]
     & {\footnotesize\color{black!60}[$+0.0019$, $+0.0044$]} & {\footnotesize\color{black!60}[$-0.0018$, $+0.0036$]} & {\footnotesize\color{black!60}[$-0.0023$, $+0.0004$]} & {\footnotesize\color{black!60}[$+0.0083$, $+0.0225$]} \\
    \rowcolor{tabzebra}Aerial & \textbf{+0.0015} & \textbf{+0.0084} & \textbf{+0.0026} & \textbf{\textminus{}0.0062} \\[-3.5pt]
    \rowcolor{tabzebra} & {\footnotesize\color{black!60}[$+0.0003$, $+0.0026$]} & {\footnotesize\color{black!60}[$+0.0043$, $+0.0124$]} & {\footnotesize\color{black!60}[$+0.0010$, $+0.0044$]} & {\footnotesize\color{black!60}[$-0.0121$, $-0.0005$]} \\
    EPV metrics & $+0.0006$ & \textbf{+0.0035} & $-0.0007$ & $+0.0017$ \\[-3.5pt]
     & {\footnotesize\color{black!60}[$-0.0005$, $+0.0018$]} & {\footnotesize\color{black!60}[$+0.0001$, $+0.0069$]} & {\footnotesize\color{black!60}[$-0.0019$, $+0.0005$]} & {\footnotesize\color{black!60}[$-0.0050$, $+0.0092$]} \\
  \end{tabularx}
\end{table}

\subsection{Permutation Test: What the Players Add}\label{res_swap_sec}

\begin{figure}[H]
  \centering
  \includegraphics[width=\textwidth]{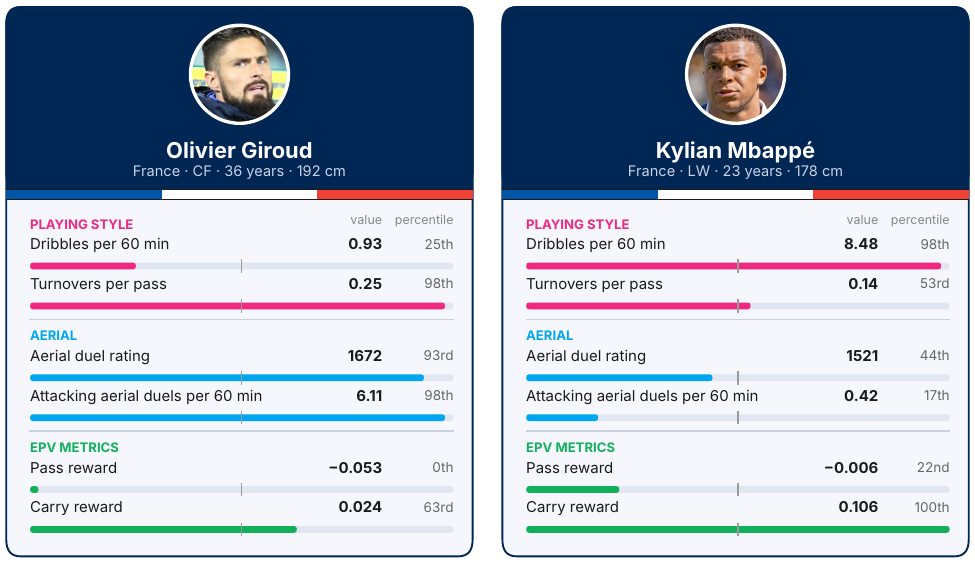}
  \caption{Pre-tournament descriptors of two French forwards. All values after empirical-Bayes shrinkage, except the aerial duel rating; rates are per 60 minutes of effective playing time, with the ball in play. Bars and percentiles: rank among the 677 players of the 2022 World Cup; the tick marks the median.\protect\footnotemark}
  \label{fig:cards}
\end{figure}
\footnotetext{\notesize Photos via Wikimedia Commons: Biser Todorov, CC BY-SA 2.0 (Giroud); Bryan Berlin / WikiPortraits, CC BY-SA 4.0 (Mbapp\'e).}

Take two well-known forwards of the
same team (\cref{fig:cards}). Olivier Giroud is a target man. He plays with his back to goal, holds the
ball up and lays it off to his teammates, and is among the best in the air.
He stays inside the penalty box, where he meets crosses and cut-backs, and he
rarely drifts wide or runs in behind the defence. Kylian Mbapp\'e is a
different type, a player of speed and space. He often drifts to the left
flank, takes the ball and runs with it, and he is at his best next to a
forward like Giroud, who keeps the ball and plays it into his runs. This is
how the football analyst among the authors describes them, and it is what
their profiles show in numbers. Giroud is in the
top few percent of the tournament for attacking aerial duels and high in the
aerial duel rating, while he rarely dribbles, adds little by his carries and
the least of all players by his passes. Mbapp\'e is the opposite: average or
below in the air, but near the top for dribbles, and first in the whole tournament
by his carry reward. The pre-tournament data alone tell the two types
apart.

The question is whether the model sees it too. We swap the descriptors of the
two players and leave everything else as it was. The final model, with three
seeds, is applied to the ten test matches, once with the true descriptors and once with the two
swapped. The forecast moves the way the profiles suggest (\cref{tab:swap}):
described as Giroud, Mbapp\'e is expected to carry the ball less often, and
Giroud, described as Mbapp\'e, more often. The probability of a shot moves the
other way: up for Mbapp\'e described as Giroud, down for Giroud described as
Mbapp\'e. With the swapped descriptors the
forecast on the test matches gets worse in every fold and every seed: the
intention log-loss rises by about 0.001 and the receiver log-loss by about
0.004, although only two players are touched.

The swap also changes the two players as targets. The height head reads the
aerial descriptors of the intended receiver, so a pass to Giroud should be
more often expected in the air than a pass to Mbapp\'e. It is, and the swap
reverses it (\cref{tab:swap}), in cross-validation and on the test matches
alike, and the height forecast of these passes gets worse. The samples are small, but the direction
is the same everywhere.

\begin{table}[H]
  \centering
  \caption{Swapping the descriptors of Giroud and Mbapp\'e on the test
  matches, mean of three seeds: the forecast at the decisions where each is on
  the ball, and
  the change in the probability of a high pass to him.}
  \label{tab:swap}
  \small
  \tabstyle\rowcolors{2}{white}{tabzebra}
  \begin{tabularx}{\linewidth}{XJcJcIcJcIcJc}
    \rowcolor{tabhead}\multicolumn{1}{lJ}{\hc{}} & \multicolumn{1}{cJ}{\hc{}} & \multicolumn{2}{cJ}{\hc{P(carry)}} & \multicolumn{2}{cJ}{\hc{P(shot)}} & \hc{High pass} \\
    \rowcolor{tabhead}\hc{Player} & \hc{Decisions} & \hc{true} & \hc{swapped} & \hc{true} & \hc{swapped} & \hc{to him} \\
    Mbapp\'e described as Giroud & about 220 & 0.51 & 0.38 & 0.053 & 0.065 & $+2\%$ \\
    Giroud described as Mbapp\'e & about 30  & 0.27 & 0.47 & 0.098 & 0.082 & $-2$ to $-3\%$ \\
  \end{tabularx}
\end{table}

\subsection{Agreement with an Expert}\label{res_expert_sec}

The data show what each player chose, not whether it was the right choice.
To see how the forecast relates to the quality of a decision, a professional
analyst watched the video of the final and checked every action on the ball in regular time in three steps:
\begin{enumerate}[leftmargin=2.2em,label=\arabic*.,font=\normalfont,topsep=2pt]
  \item the intention: does he agree with it, and if not, which one was better;
  \item for a pass he agrees with: was there a better receiver;
  \item for a carry he agrees with: was there a better direction.
\end{enumerate}

\begin{table}[H]
  \centering
  \caption{The analyst's verdicts on the passes and carries of the final. $p$: mean
  probability the model gives to the action the player chose. Top receiver: how
  often the model's most likely receiver is the actual one.}
  \label{tab:expert}
  \small
  \tabstyle\rowcolors{2}{white}{tabzebra}
  \begin{tabularx}{\linewidth}{XJcIcIcJXJcIc}
    \rowcolor{tabhead}\hc{Pass, analyst says} & \hc{$n$} & \hc{$p$} & \hc{Top receiver} & \hc{Carry, analyst says} & \hc{$n$} & \hc{$p$} \\
    Agrees            & 675 & 0.82 & 63\% & Agrees              & 620 & 0.82 \\
    Another receiver  & 40  & 0.91 & 31\% & Another direction   & 5   & 0.75 \\
    Another action    & 7   & 0.61 & --   & Another action      & 8   & 0.53 \\
  \end{tabularx}
\end{table}

The final is a test match, so the models have not seen it; the forecasts are those
of the five fold models of two seeds. We use the decision points that the model
scores and the analyst annotated (\cref{tab:expert}). The analyst agreed with the
player in about 95\% of them; where he did not, he mostly agreed with the pass
but preferred another receiver. This is one match, and a final, usually played by
strong teams. The contested decisions are few, so what the models do on them is an
illustration rather than a measurement.

The model agrees with the analyst in a useful way. When he prefers another type
of action, the model also gives the player's choice a lower probability
(AUC 0.74), and in about two of five of these decisions it ranks the analyst's
preferred action first. When he prefers another receiver, the model is just as
sure of the pass, but it ranks the actual receiver first in only 31\% of these
passes, against 63\% when he agrees. The model learns from all players: most of
their decisions are good, and their mistakes are rare, differ and average out. So a
decision it finds unlikely is often one an expert would question. Like any wisdom
of the crowd, this can be wrong: the model knows what players usually do, not what
is best, and learns a common mistake as normal.

The descriptors move the forecast towards the player's own habits, and habits cut
both ways. A player who cannot dribble is rightly expected to pass, but a strong
dribbler who goes into one dribble too many does what is normal for him, and the
descriptors make that choice less surprising. They raise the probability of the
habitual choice, contested or not. This is what a player-aware model should do: it
explains a choice by who made it, but does not judge it. Judging it is the step
from forecasting to evaluation.

We ranked the decision points of
the final by how much the descriptors raise the probability of the action the
player chose (\cref{tab:top20}). Nineteen of the top twenty are choices
between passing and carrying, one is a shot, and almost all are made by
attacking players and midfielders. Mostly the descriptors make a carry more
likely: for Mbapp\'e, Coman, De Paul and Kolo Muani the model without them
leaned towards a pass. In seventeen of the twenty the analyst endorsed the
decision.

\begin{table}[H]
  \centering
  \caption{The twenty decision points of the final where the player
  descriptors (PD) raise the probability of the chosen action most. The forecast
  over pass, carry, shot and clearance (Clear), in percent, without and
  with PD; bold: the action the player chose. Analyst: the action he would choose. Minutes as
  on the match clock.}
  \label{tab:top20}
  \footnotesize
  \setlength{\tabcolsep}{4.6pt}
  \tabstyle\rowcolors{3}{white}{tabzebra}
  \begin{tabular}{cJlJrIrIrIrJrIrIrIrJlIl}
    \rowcolor{tabhead}\multicolumn{1}{c|}{} & & \multicolumn{4}{c|}{\hc{Without PD, \%}} & \multicolumn{4}{c|}{\hc{With PD, \%}} & & \\
    \rowcolor{tabhead}\hc{Minute} & \hc{Player} & \hc{Pass} & \hc{Carry} & \hc{Shot} & \hc{Clear} & \hc{Pass} & \hc{Carry} & \hc{Shot} & \hc{Clear} & \hc{Chose} & \hc{Analyst} \\
    90+9 & Kingsley Coman & 60.1 & \textbf{39.8} & 0.0 & 0.0 & 27.0 & \textbf{73.0} & 0.0 & 0.0 & carry & pass \\
    30 & Nicolás Tagliafico & \textbf{47.9} & 51.9 & 0.0 & 0.2 & \textbf{67.4} & 32.1 & 0.0 & 0.5 & pass & pass \\
    58 & Kylian Mbappé & 59.3 & \textbf{40.5} & 0.0 & 0.2 & 42.7 & \textbf{57.2} & 0.0 & 0.1 & carry & carry \\
    38 & Rodrigo De Paul & 41.8 & \textbf{58.1} & 0.0 & 0.0 & 25.3 & \textbf{74.7} & 0.0 & 0.0 & carry & carry \\
    31 & Rodrigo De Paul & 69.2 & \textbf{30.8} & 0.0 & 0.0 & 53.2 & \textbf{46.8} & 0.0 & 0.0 & carry & carry \\
    5 & Alexis Mac Allister & 38.3 & 0.9 & \textbf{60.8} & 0.0 & 24.1 & 0.4 & \textbf{75.5} & 0.0 & shot & shot \\
    49 & Randal Kolo Muani & 64.9 & \textbf{34.5} & 0.0 & 0.6 & 50.4 & \textbf{49.1} & 0.0 & 0.6 & carry & carry \\
    90+6 & Nicolás Tagliafico & \textbf{54.2} & 43.2 & 2.4 & 0.1 & \textbf{68.6} & 29.2 & 2.1 & 0.1 & pass & pass \\
    36 & Kylian Mbappé & 57.1 & \textbf{41.9} & 0.8 & 0.1 & 43.0 & \textbf{56.2} & 0.7 & 0.1 & carry & carry \\
    72 & Kingsley Coman & 58.8 & \textbf{40.9} & 0.0 & 0.2 & 44.7 & \textbf{55.0} & 0.0 & 0.2 & carry & carry \\
    44 & Marcus Thuram & 55.9 & \textbf{44.1} & 0.0 & 0.0 & 41.9 & \textbf{58.1} & 0.0 & 0.0 & carry & carry \\
    45+6 & Lionel Messi & 61.7 & \textbf{37.9} & 0.1 & 0.3 & 48.2 & \textbf{51.4} & 0.1 & 0.3 & carry & carry \\
    73 & Kingsley Coman & 26.2 & \textbf{73.8} & 0.0 & 0.0 & 13.3 & \textbf{86.7} & 0.0 & 0.0 & carry & carry \\
    43 & Randal Kolo Muani & 68.1 & \textbf{25.2} & 0.0 & 6.7 & 55.8 & \textbf{38.0} & 0.0 & 6.2 & carry & other carry \\
    65 & Alexis Mac Allister & \textbf{31.6} & 68.1 & 0.2 & 0.1 & \textbf{44.2} & 55.5 & 0.2 & 0.1 & pass & pass \\
    5 & Kylian Mbappé & 63.1 & \textbf{30.8} & 0.0 & 6.1 & 53.7 & \textbf{43.4} & 0.0 & 2.8 & carry & pass \\
    18 & Kylian Mbappé & 77.2 & \textbf{22.8} & 0.0 & 0.0 & 64.6 & \textbf{35.4} & 0.0 & 0.0 & carry & carry \\
    45+2 & Marcus Thuram & 50.5 & \textbf{49.4} & 0.1 & 0.0 & 38.1 & \textbf{61.8} & 0.0 & 0.1 & carry & carry \\
    75 & Enzo Fernández & 51.3 & \textbf{31.3} & 0.1 & 17.4 & 45.7 & \textbf{43.6} & 0.1 & 10.6 & carry & carry \\
    21 & Alexis Mac Allister & \textbf{55.0} & 44.1 & 0.7 & 0.2 & \textbf{67.1} & 32.4 & 0.3 & 0.2 & pass & pass \\
  \end{tabular}
\end{table}

\subsection{What Did Not Help}\label{res_negative_sec}

We also tried the following descriptors and components, and they did not help.
Some were tested in full cross-validation, others only on an earlier split or
with one seed.

\begin{itemize}[label={},leftmargin=0pt,labelwidth=0pt,labelsep=0pt,itemindent=0pt,itemsep=3pt,topsep=4pt]
  \item \textbf{A gate that switches the descriptors by situation:} by the type of
  play (open play or the kind of set piece), the quarter of the pitch along its
  length, and the channel across it (five channels, and also three, with the two
  flanks and the two half-spaces merged). The intuition is similar to feature-wise
  modulation \citep{perez2018film}, where a context scales the features. The gate
  learned a sensible map: at corners it opened the height of a player and closed his
  style. Still, the receiver got worse by $0.016$ to $0.024$, while a gate held open
  matched the model without it, so the gate itself does the harm. With more matches
  it may work.
  \item \textbf{A stochastic imputer} that samples the locations of unseen players and
  is trained together with the decision model. The receiver got worse by about $0.05$,
  in every seed. We still find the idea promising. The decision model only links its
  inputs to the outcome and knows nothing of how a player moves, while an imputer is a
  task of its own that learns this motion.
  \item \textbf{Urgency.} Raw minute and score overfit, so we tried a single smooth quantity,
  $\operatorname{clip}(\Delta\mathrm{goals},-2,2)\cdot\min(\mathrm{minute}/90,1)/2$.
  It did not improve the intention.
  \item \textbf{Team strength,} our Glicko ratings of the two national teams
  \citep{shelopugin2026modified}. The intention got worse by
  $0.0046$ $[0.0030, 0.0062]$ and the receiver by $0.0037$ $[0.0000, 0.0076]$ (two
  seeds): the ratings are the same for a whole match, so the model probably learns
  the matches.
  \item \textbf{Acute physical load} of the teammate, his recent runs and sprints. The receiver got slightly worse.
  \item \textbf{FIFA video-game ratings.} The overall rating, pace, shooting,
  passing, dribbling and defending, in several combinations. On top of the final
  model the intention got worse by $0.0016$ $[0.0000, 0.0033]$, and the receiver did
  not improve (two seeds). This surprised us: the players of a World Cup are the best
  known, and their ratings should be the most carefully made.
  \item \textbf{Pass and carry directions:} forward, back, left and right. With this
  few players such a detailed profile is probably learned by heart.
  \item \textbf{Split EPV metrics.} The gain when the action keeps the ball and the
  loss when it is turned over, kept apart to separate a safe player from a risky one.
  The risk is probably already carried by the turnovers per pass.
  \item \textbf{Another way to shrink the descriptors:} two seasons, a weight that
  halves for every year, and a correction for the strength of the opponent
  \citep{shelopugin2026constructing}. It was slightly worse than the simple rates.
  \item \textbf{Defensive descriptors of the nearest opponent.} Tackles,
  interceptions and tackles against dribbles, added through a third matrix
  (\cref{fusion_sec}). Nothing changed. Raw counts of defensive actions do not describe
  a defender well, and we do not yet have a metric that does.
  \item \textbf{The position label.} The receiver improved by $0.006$, but the pass
  end point got worse by $0.014$. In modern football the label means less and less,
  and the style descriptors describe the role better.
  \item \textbf{Possession features in every head,} not only in the intention. The
  intention improved by $0.009$, but the receiver got worse by about $0.007$.
  \item \textbf{The style of the teammates} in the receiver head. The gain on
  players the model never saw shrank from $-0.0143$, which excludes zero, to
  $-0.0074$, which does not.
  \item \textbf{Shooting descriptors.} The carry share probably already says enough.
  \item \textbf{The preferred foot.} To use it, the model would need to know on which
  foot the ball is, and broadcast tracking is too rough for that.
  \item \textbf{Early fusion} of all descriptors into the encoder. Worse than none on every head (\cref{fusion_sec}).
  \item \textbf{Velocity at disappearance,} held while the player stands at his last
  location. The receiver improved by $0.0065$, within noise by match.
\end{itemize}

\section{Limitations and Future Work}\label{limits_sec}

Most limits of this study come from the data rather than the method, and each
points to a next step. We list the limits first, then the steps.

\subsection{Limitations}

\begin{itemize}[label={},leftmargin=0pt,labelwidth=0pt,labelsep=0pt,itemindent=0pt,itemsep=3pt,topsep=4pt]
  \item \textbf{Few matches.} One tournament gives 54 usable matches: 44 for
  cross-validation and ten for the test. A national team plays only a handful
  of them.
  \item \textbf{Descriptors from clubs, predictions for national teams.} The descriptors come from club
  seasons, but the forecast is for national teams. The two settings differ: another coach, another role, and a player from a strong club may play for a weak
  national team, where he gets the ball far more often.
  \item \textbf{Selection by the camera.} The model is fitted and scored only on
  moments with a usable frame.
  These are not a random sample of decisions. During replays and shots of the
  crowd or the bench there is no tracking, and the broadcast cuts away mostly
  in quiet moments, while shots are almost always on camera. A World Cup
  broadcast cuts away more often than a club one. Conclusions about decisions
  in general carry this selection. The limit comes from broadcast video, not
  from the method: with in-stadium tracking every moment has a frame.
  \item \textbf{Noisy data.} In places the provider names the wrong player on
  the ball, which we had to correct against the StatsBomb events
  (\cref{data_sec}); the tracks of players off the ball may still be swapped
  in places we did not catch, and such errors add noise to the model.
  \item \textbf{Uneven coverage.} Players outside the leagues the event data follows
  have fewer or no descriptors. A missing descriptor is filled with a value typical of
  the player's position, but such a player has usually played little in a strong
  league and is likely weaker than typical.
  \item \textbf{A constructed target.} The target of the pass end point is our construction, not an
  observation. Where the receiver would take the ball is not recorded: we
  build it from the receiver's position and velocity, carried at the same
  speed over the flight time, plus a learned correction. The assumption of a
  constant speed is crude, and the precision a pass needs varies with the
  situation: some passes must be exact, others may land metres off without
  cost, while the loss treats them alike. Results for this head, the least
  stable one across seeds, should be read with care.
  \item \textbf{A selected group.} The World Cup players are a selected group. The strongest teams play
  the most matches, since they go furthest in the knockout rounds, and almost
  every match has at least one strong or middling team: two weak teams rarely
  meet. The players also differ less from each other than in a club
  competition, which leaves the model less to tell them apart by, so the
  effect of the descriptors may be smaller here than in a club competition.
\end{itemize}

\subsection{Next Steps}
\begin{itemize}[label={},leftmargin=0pt,labelwidth=0pt,labelsep=0pt,itemindent=0pt,itemsep=3pt,topsep=4pt]
  \item \textbf{Full tracking.} In-stadium tracking sees every player at every
  moment: there is no off-camera state to reconstruct, no selection by what the
  camera shows and no leak to guard against. It is also recorded at 25--50~Hz,
  against the effective 15~Hz here. It may seem that the missing players matter
  little, since the decision depends mostly on those near the ball. But without
  them a whole family of auxiliary models, such as pitch control, cannot be
  computed reliably, and such models could add to the forecast.
  \item \textbf{Descriptors from the same competition.} With club tracking, descriptors could be computed on a
  rolling window, from matches before a date, and used to forecast the club
  matches after it, so that they describe the player in the setting where he
  is forecast. Our descriptors also come from event data: plentiful but coarse,
  which is what let a small tracking set borrow from many seasons. With a large
  tracking set, the same descriptors could be computed on tracking itself.
  \item \textbf{A decision at every touch.} A player decides again at every
  touch. We already split a run with the ball at every recorded event, so a
  carry, a dribble and the carry after it are three decisions, but the touches
  within one carry are not recorded. Detecting each touch would turn a carry
  into a chain of short decisions with observed targets: each touch is aimed at
  the next. It would also separate a failed first touch, most likely aimed
  close to the player, from a run that was lost later.
  \item \textbf{How much control he had.} We leave out the actions made without
  control, but the event data do not record control, so the line is drawn by the
  type of the event. Clearances show where this is too coarse. Those made in a duel are
  out, but a defender who hooks an awkward bouncing ball away over his own head
  is still in, next to one who had time to look up, though a pass or a carry was hardly
  an option for him. The height and the speed of the ball and the pressure on the player at
  the touch could tell such cases apart, or give each action a degree of control instead of a
  yes or no.
  \item \textbf{Weaker competitions.} A World Cup gathers the strongest players,
  and the knockout rounds the strongest teams: the best are compared with the
  best, and they differ less than the players of an ordinary league. Where
  players differ more, the descriptors may matter more; but players from
  weaker teams or youth football also have thinner event data. The same caution applies to the expert annotation of the
  final, in which the analyst endorsed about 95\% of the decisions: less
  prominent matches may look different.
  \item \textbf{Match-level context.} Quantities fixed for a whole match, such
  as the strength of the two teams, did not help here: with a few dozen
  training matches, such a signal has only a few dozen values to learn from. A
  season of club data may make it useful.
  \item \textbf{How precise a pass must be.}\label{precision_item} A cut-back
  across the six-yard box must be accurate to a few tens of centimetres; a pass
  between two centre backs under no pressure can be off by two metres without
  cost. The spread of our end-point Gaussian describes how much end points vary
  in the data, not how much precision the situation demands. Modelling that
  precision would separate a poor execution from a reasonable miss.
  \item \textbf{Finer targets.} The speed of a pass, which separates a driven
  cut-back from a soft lay-off, or the direction of a shot, could be added as
  further heads once there is enough data to learn them.
  \item \textbf{Separate models for set pieces.} Set pieces are too rare here to
  model apart (\cref{tab:counts}). With a season of club data, a model for
  throw-ins alone could single out the players who throw far, and one for
  corners those who deliver them well. The model of open play would gain too:
  it would no longer have to learn from set pieces, where even the rules
  differ, such as the distance the opponents must keep from the ball.
  \item \textbf{Team style and tactics.} We describe the players, but not how their
  team plays. Corners are a clear example: some teams play them short, others cross
  into the box, and knowing which would improve the forecast. The same holds for how
  a team builds up from the back or how directly it attacks. National teams play too
  few matches to measure this; club data would allow it.
  \item \textbf{New descriptors, found by the errors.} The descriptors here
  are the ones we could think of and measure. A natural loop is to train the
  forecast, look at where it fails, and ask which skill of the player would have
  explained the choice; then measure that skill and test it by ablation.
  \item \textbf{Fewer aerial descriptors.} Three descriptors now describe a player in
  the air: the rating, the height and the rate of aerial duels. The last two partly
  tell how far to trust the rating: few duels make it unreliable, and without duels
  the height is the best guess. Glicko-2 measures this directly with its rating
  deviation, which grows when a player has few duels or has not played for a while.
  The rating and its deviation could replace the three.
  \enlargethispage{\baselineskip}
  \item \textbf{More expert annotation.} More matches and more than one analyst,
  so that the agreement between model and expert can be estimated rather than
  illustrated.
  \item \textbf{Inputs that need every player.} Our encoder is already a
  graph network over all players in the frame. With full tracking, inputs that
  need all twenty-two players, such as pitch control, become reliable
  (see the first step above).
  \item \textbf{A better imputer.} Filling in unseen players inside the decision
  model did not help here, but the idea remains attractive: an imputer learns
  how players move, which the decision model does not. One that also reads the
  visible players, or is first trained on full tracking with a simulated
  camera, may pay off. Both this imputer and the velocity at disappearance
  (\cref{res_negative_sec}) rest on the velocity of a player, which broadcast
  tracking measures roughly; with a precise velocity they may work.
  \item \textbf{A model of the outcome.} The natural extension of this model
  is a model of what the intentions lead to: whether a pass reaches its
  receiver, whether a carry keeps the ball, whether a header is won. The same
  descriptors should help there too, and probably more than here. Anyone can
  intend a difficult pass, but only some players complete it; and the EPV
  rewards already measure what a player's actions achieve, not only what he
  tries.
  \item \textbf{From forecasting to improving decisions.} The expert annotation
  suggests that most decisions are already good, but not all. Reinforcement
  learning is the natural next step. A player-aware forecast of what each
  player would do, and can do, is the behaviour model such methods need, and
  it keeps any suggested improvement within the reach of the player who has to
  carry it out. It would also show where a player's habits cost his team, such
  as a strong dribbler who goes into one dribble too many.
\end{itemize}

\section{Discussion and Conclusion}\label{conc_sec}\label{disc_sec}

How the players off camera should be filled in depends on the task. For
describing a match, such as counting how far each player ran, a reconstruction
made with hindsight, from where the players appear later, is the right tool.
For forecasting a decision it is the wrong one: at the moment of the pass the
future is not known, and the estimates leak it. We could tell whether the
provider's estimates are causal only by comparing them with later sightings,
and the receiver gain they bring here is larger than any modelling gain we
report. It would help users if providers described in their documentation how
such estimates are made.

In reinforcement learning terms \citep{sutton2018reinforcement}, the intention
is the action and our forecast is the policy of the player on the ball. What
then happens is the response of the environment, described by a \emph{model}
in the reinforcement learning sense: does the pass reach the receiver or is it
intercepted, does it deflect off a defender, does the striker control it, does
he win the header. We do not model this here. A full simulation needs more: where the other players, teammates and opponents alike, move while the
ball travels. Our forecast is one part of such a simulator, the decision of
the player on the ball, and the part where knowing who is on the pitch matters
most.

The choice of receiver depends first on who is free: knowing where the unseen
players stand helps it several times more than knowing who the players are. For the
choice of action the two help about equally, and both gains are small. Most of what the descriptors add comes from a few of them: two of our own
metrics, the EPV rewards and the aerial duel rating, and a few simple rates of
style. Better metrics of what players do may add more.

Players are not interchangeable, and a forecast of their decisions should know who
they are. A small set of descriptors, measured before the tournament and added late,
inside the prediction heads, improves the forecast of the action and of the receiver,
even for players the model never saw. Where a professional analyst questions a
decision, the model finds it less likely too.

\section*{Acknowledgements}

Andrei Shelopugin thanks Nikita Kozodoi for consultations on machine learning.

\newpage
\bibliographystyle{plainnat}
\bibliography{references}

\end{document}